\documentclass[OA]{InterPore}
\usepackage[version=4]{mhchem}
\usepackage{siunitx}
\usepackage{placeins}
\setcitestyle{authoryear,round}

\artcategory{Technical Note - Preprint (not peer reviewed)}

\vol{}
\iss{}
\cpyear{2026 Preprint}
\doi{}
\recdate{}
\accdate{}
\pubdate{}
\vordate{}
\rhauthor{Bozkurt et al.}
\citethisarticle{}
\makeatletter
\AtBeginDocument{\let\@recdate\@empty\let\@accdate\@empty\let\@pubdate\@empty\let\@vordate\@empty\let\@citethisarticle\@empty}
\def\OAstatement{\leftskip107.5pt\strut\par\strut\par\strut\par}
\makeatother

\graphicspath{
    {./Figures/}
    {./logo/}
    {./figures/}
}

\newcommand{\figorbox}[2]{%
  \IfFileExists{#1}{\includegraphics[width=#2]{#1}}{%
    \fbox{\parbox[c][3.2cm][c]{\dimexpr#2-2\fboxsep-2\fboxrule\relax}{\centering\footnotesize\texttt{\detokenize{#1}}}}}}

\begin{document}

\title{Where does it precipitate? A pore-scale framework for linking flow simulation to image analysis in microfluidic experiments}

\author[1\orc{0000-0003-4916-4164}]{Kerem Bozkurt}
\author[1\orc{0000-0002-4476-8017}]{Holger Class}
\author[2\orc{0000-0002-1758-9427}]{Felix Weinhardt}

\affil[1]{Institute for Modelling Hydraulic and Environmental Systems, University of Stuttgart, Stuttgart, Germany}
\affil[2]{Department Technical Biogeochemistry (TECH), Helmholtz Centre for Environmental Research -- UFZ, Leipzig, Germany}

\corau{Kerem Bozkurt, \email{kerem.bozkurt@iws.uni-stuttgart.de}}

\abstract{
Understanding how precipitation changes flow in porous media requires knowing not just how much mineral forms, but where it forms relative to the pore structure and local flow conditions. Microscopy images reveal the spatial distribution of precipitates, and pore-scale flow simulations can provide the velocity field on the same grid. We combine these approaches into a workflow for quantitative and reproducible analysis. Depth-averaged (pseudo-3D) Stokes flow simulations use segmented image geometries and are repeated as precipitation progresses, so that the velocity-based regions can be updated. The results divide the pore space into regions based on distance from solid surfaces and local flow velocity. Jacobs' selectivity index, adapted from ecology, then compares the share of precipitate in a region with the share of the available pore space that the region occupies. It ranges from $-1$ (region avoided) through 0 (precipitate in proportion to the available area) to $+1$ (region strongly preferred). We illustrate the workflow on an enzymatically induced carbonate precipitation (EICP) experiment. When the regions are fixed at the initial pore geometry, precipitate is at first strongly concentrated near solid surfaces and in low-velocity regions, but it becomes distributed almost in proportion to the available area (index close to 0) as the pore space fills. When precipitate is treated as connected clusters, a clear preference for the region near the surfaces remains up to 27\,\% filling, and when the velocity regions are updated during the experiment and applied to the newly formed precipitate, a clear preference for the low-velocity regions remains for most of the experiment. An incremental analysis indicates that, after the first stage, new precipitate is no longer concentrated near the surfaces but mostly grows on existing precipitate. The answer to where precipitation occurs therefore depends on how the regions are defined, which makes an explicit and reproducible definition essential.}


\whypapermatters{Images show where a mineral forms, and simulations show what the flow does there, but neither alone explains how precipitation changes transport. This note shows how to combine them: pore-scale flow fields define regions of the pore space, and Jacobs' selectivity index quantifies, on one area-corrected scale, where precipitate forms. In the example, precipitate is first concentrated near the pillar surfaces, where the flow is slow, but whether this concentration persists depends on how the regions are defined. The approach applies to any segmented time-lapse series with a matching flow field, such as mineral precipitates, attached bacteria, or deposited colloids.}
\maketitle

\section{Introduction}
Microfluidic porous media enable direct visualization of processes such as biomineralization and biofilm growth at the pore scale \citep{Elmaloglou2022,Wang2019,Kurz2022}.  This allows for the observation of temporal changes within the pore space, such as the formation and growth of mineral precipitates. Image processing and analysis can then be used to quantify mineral accumulation and changes in porosity, while flow simulations provide estimates of the resulting permeability \citep{Krach2025,KrachVA}. Furthermore, examining the spatial distribution of precipitates can provide insights into where they accumulate relative to the pore geometry and local flow conditions. The same amount of mineral can reduce permeability very differently depending on whether it forms e.g. in the main flow paths or in dead-end pores \citep{Weinhardt2021,Weinhardt2022}.  Therefore, it is important to quantify how precipitates are distributed within the pore space.

Microscopy images reveal the spatial distribution of precipitation but do not directly provide information about local flow conditions. Advanced experimental techniques, such as micro-particle image velocimetry ($\mu$PIV) \citep{Lindken2009}, can be employed to quantify the local flow field. However, these techniques are experimentally demanding, and the introduction of tracer particles may interfere with the underlying precipitation processes, potentially affecting the experimental results.
Alternatively, pore-scale flow simulations based on the segmented geometry can provide velocity fields \citep{Krach2025,KrachVA}. Combining these flow fields with microscopy images allows the distribution of precipitates to be examined in relation to local flow conditions. Without a quantitative measure, however, such comparisons remain qualitative. In other words, it is difficult to say how strongly precipitation favors certain locations in the pore space, e.g.\ whether it concentrates at particular spots or occurs independently of the local flow velocity, how this changes as the pore space fills, or how results from different experiments or conditions can be systematically compared.

In this Technical Note, we present a framework for relating the spatial distribution of mineral precipitates to pore geometry and local flow conditions. We quantify how precipitates are distributed across different regions of the pore space, such as near solid surfaces or in low-velocity regions. Specifically, we:
\begin{enumerate}
\item Present a workflow that combines pore-scale flow simulations with image analysis, defines regions based on distance to solid surfaces and local velocity, and updates the velocity regions as the pore geometry evolves.
\item Describe how the precipitate is distributed across the whole device, using maps of subregions, the subregion deviation, and the profile along the flow direction, as an overview before the local analysis.
\item Apply Jacobs' selectivity index \citep{Jacobs1974}, originally developed in ecology, to quantify where precipitation accumulates while accounting for differences in available pore area.
\item Apply the workflow using an existing EICP experiment as an example and provide the corresponding scripts and data.
\end{enumerate}

\section{Framework}

\subsection{Overview and input data}
\label{sec:overview}

The analysis starts with a reference image acquired before precipitation, from which the pore-space and solid (pillar) masks are obtained. A time series of precipitate masks is then registered to the reference image. Pixels on the pillars are excluded, so that precipitate is counted only in the pore space. The pore space is then divided into two complementary regions according to a chosen criterion, for example close to or far from the pillars, or low or high local velocity. For the velocity-based division, a velocity field corresponding to the same pore geometry is also needed and mapped onto the image grid. The workflow consists of five steps: image processing (Section~\ref{sec:images}), obtaining the velocity field (Section~\ref{sec:sim}), describing the distribution of the precipitate across the porous domain (Section~\ref{sec:precip_distribution}), defining the two regions (Section~\ref{sec:regions}), and calculating Jacobs' selectivity index for each image (Section~\ref{sec:jacobs}).

From the three EICP experiments of~\citet{Weinhardt2022}, we chose the experiment \textit{Quasi-2D-2} as the application example because it covers a wide range of precipitation levels (from initial nucleation to a precipitate fraction of 67.7\% of the pore space) and includes stepwise flow-rate changes, making it a demanding test of the time-resolved analysis. 
For this experiment, we used the pseudo-3D pore-scale flow simulation with the analytical Stokes-VA approach described in~\cite{KrachVA}, implemented through the MicroSim tool (v0.1.0, \cite{Weinhardt2026}), a freely accessible, web-based simulation tool integrated into the European Galaxy platform. The simulation was performed on the initial pore geometry before precipitation, and the resulting velocity field was scaled to match the experimental Darcy velocity (Section~\ref{sec:sim}). The data and analysis scripts are stored in a DaRUS repository \citep{Bozkurt2026Dataset} and will be made publicly available with a DOI after peer review.

\paragraph{Terminology.} Several terms are used throughout this note; Table~\ref{tab:terms} summarizes them for quick reference.

\begin{table}[htbp]
\tbl{Terms used in this note.
\label{tab:terms}}
{\footnotesize
\begin{tabular}{@{}p{0.30\columnwidth}p{0.62\columnwidth}@{}}
\rowrule
\TCH\textbf{Term} & \textbf{Meaning}\\
\rowrule
Near / far zone & Pore pixels within / beyond 4\,pixel of the nearest pillar surface (fixed in time)\\
Low- / high-velocity region & Pore area with velocity below / above a threshold ($0.797\times$ the median velocity)\\
Checkpoint & Selected frame at which the flow simulation is repeated on the current pore geometry\\
Cumulative $D$ (main analysis) & $D$ calculated from all precipitate accumulated since the first frame\\
Incremental (windowed) $D$ & $D$ calculated from the newly formed precipitate in each interval (between two checkpoints, or a step of 5 percentage points in precipitate fraction), using the pore area still available at the beginning of that interval\\
Growth / nucleation & New precipitate connected to / not connected to existing precipitate at the beginning of the interval (SM, Section~S8)\\
\rowrule
\end{tabular}}
\end{table}

\subsection{Image processing}
\label{sec:images}
Initial image processing was performed in MATLAB (MathWorks) in three consecutive steps: (i) generation of a binary mask of the porous structure, (ii) registration of all time-resolved frames to a common reference frame, and (iii) segmentation of the \ce{CaCO3} precipitates within the pore space. Because the mask is created from the initial frame and reused for all subsequent frames, image registration is important to ensure a consistent pixel-by-pixel arrangement.

\paragraph{Mask generation.} The first frame of the experiment (the pre-injection reference image, Figure~\ref{fig:regions}a) was used to define the geometry of the microfluidic flow cell. The image was rotated by a fixed correction angle to align the pillar array with the image axes, cropped to the region of interest containing the porous domain, denoised with a non-local means filter, and binarized using Otsu's global thresholding method. Small spurious objects were removed with area-opening operations, and the pore space (free-flow region) was filled using a flood-fill operation. Every pixel that was not classified as part of a pillar was defined as free-flow region (Figure~\ref{fig:regions}b). The physical pixel size was calculated by mapping the known physical chip dimensions ($20.5 \times 11.9$~mm) onto the final mask dimensions (Section~\ref{sec:application}).

\paragraph{Image registration.} During the experiments, small rigid shifts of the field of view can occur between frames. To ensure that the same physical location corresponds to the same pixel in every frame, all images were registered onto the initial reference frame. Both the reference image and each subsequent image were converted to grayscale and intensity-normalized followed by 8-bit conversion. The shift between each frame and the reference frame was estimated by phase correlation (MATLAB \texttt{imregcorr}) with a translation-only transform, since only in-plane translations were expected. The estimated translation was applied with \texttt{imwarp}, and the result was resampled onto the pixel grid of the reference frame, so that the registered frames and the mask share the same grid.

\paragraph{Image segmentation.} Each registered frame was rotated and cropped in the same way as the mask, denoised with a Wiener filter, and multiplied by the binary mask so that only the pore space was analyzed. Precipitates were identified by applying an intensity threshold: pixels with an intensity greater than 240 were classified as precipitate. A fixed empirical threshold, rather than an adaptive one, was used so that the precipitate criterion remained constant across all time points of the experiment. The resulting precipitate mask was cleaned with an area-opening operation, and the remaining open (void) pore space was obtained by subtracting the precipitate mask from the pore mask. For each frame, the segmentation was saved as a labeled image in which the free-flow region was shown in black and the solid pillars in gray, as in the reference mask (Figure~\ref{fig:regions}b), while the detected precipitates were assigned a separate value. This allowed the precipitated and remaining void areas to be measured over time.

\subsection{Flow simulation}
\label{sec:sim}

\paragraph{Simulation tool.} The velocity fields were computed with the Stokes-VA approach \citep{KrachVA}, implemented in the Pseudo-3D-Stokes module, a DuMu$^\mathrm{x}$ simulation module \citep{Koch2021} for flow in microfluidic cells with varying aperture. We used it through the MicroSim (v0.1.0, \cite{Weinhardt2026}),
a freely accessible, web-based simulation tool
integrated into the European Galaxy platform. The module treats the quasi-2D cell as a pseudo-3D channel: the flow is vertically averaged over the local aperture, and a drag term formulated from the local geometry accounts for the effect of the varying aperture. This allows the flow in large, heterogeneous microfluidic domains to be computed at low cost for a series of image snapshots.

\paragraph{Input and output.} The tool takes an 8-bit grayscale PGM image in which each pixel encodes the local aperture of the cell (0 is fully closed, 255 is fully open), together with the pixel size and the channel height, and returns the pressure and velocity fields as a VTU file. The flow is driven by a fixed pressure difference between inlet and outlet. The aperture images were generated from the segmented microscopy images following the reconstruction approach of \citet{Weinhardt2022}, assuming a frustum-shaped geometry of the precipitates. As the 2D projections do not provide information on the vertical extent of the precipitates, the precipitates were assumed to grow upwards from the channel bottom. For each pixel segmented as precipitate, the local precipitate height was estimated from the Euclidean distance to the nearest void pixel and a prescribed slope angle of $72^\circ$. Following~\cite{KrachVA}, precipitates were assumed not to span the entire channel height. The maximum relative precipitate height was set to $0.90$ for \textit{Quasi-2D-2}, based on preliminary comparisons between simulated and experimentally determined permeabilities \citep{KrachVA}. The local aperture was then obtained by subtracting the reconstructed precipitate height from the channel height and linearly mapping the resulting aperture to grayscale values between 0 and 255. Pillars were assigned a grayscale value of 0, while unobstructed pore-space pixels were assigned a value of 255.

\paragraph{Use in the workflow.} The simulated velocity field of the initial pore geometry is used to define the low- and high-velocity regions (Section~\ref{sec:vel}) and the shear stress field (Section~\ref{sec:shear}). The simulation is repeated on the geometry at selected checkpoints to update these regions during precipitation. The simulation also provides the permeability of the porous medium, which is not analyzed in this note.

\subsection{Distribution of precipitate across the porous domain}
\label{sec:precip_distribution}

Before examining local preferences relative to pore surfaces or flow conditions, it is useful to characterize how the precipitate is distributed across the device as a whole. The locations of the injection points and flow rates may influence the resulting precipitation patterns. Understanding the spatial distribution of precipitates is important because, while porosity primarily depends on the total volume of precipitation, permeability is also strongly influenced by where the precipitates form \citep{Thullner2002}. Precipitation concentrated near the inlet or within critical flow pathways can obstruct pore throats, leading to a substantially bigger reduction in permeability than would occur if the same amount of precipitate were distributed uniformly throughout the pore network \citep{Hommel2018, Weinhardt2022}. A homogeneous distribution of precipitates is generally desirable for soil improvement applications \citep{Whiffin2004}, whereas localized precipitation may be advantageous for sealing applications \citep{Phillips2013}. Therefore, we characterize the spatial distribution of precipitates across the entire microfluidic device and along the flow direction.

Each segmented image was divided into subregions of $128\times128$\,pixel ($\sim$1.15\,mm); the incomplete blocks at the right and bottom edge of the analysis window (about 4\,\% of the pore space) were not included. For each subregion, the precipitate fraction of the pore space was calculated as the number of precipitate pixels divided by the number of free flow area (pore) pixels in this subregion. Subregions that contained less than half of the median pore area of all subregions (subregions that are mostly solid) were excluded, because their precipitate fraction is based on only a few pore pixels and is therefore noisy and not representative of the pore space. To compare different frames, the subregion values were divided by the average of all subregions in the same frame, which gives the relative precipitate fraction. The resulting values can be interpreted as follows: a value of 1 indicates average precipitation, and values above (below) 1 indicate more (less) precipitation than average.

In addition, we analyze the homogeneity of the precipitate distribution using the subregion deviation, calculated as the standard deviation of the subregion values divided by their mean. A value of 0~\% indicates a perfectly uniform distribution, while higher values indicate heterogeneity across the microfluidic device. To describe the distribution along the flow, the relative precipitate fraction was additionally calculated along the flow direction from the inlet (0) to the outlet (1).

\subsection{Region definitions}
\label{sec:regions}

\subsubsection{Near and far zones}
The near and far zones were defined from the pillar mask using a Euclidean distance transform, which gives the distance from the center of each pore pixel to the center of the nearest pillar pixel. A pore pixel was assigned as a whole to the near zone if this distance was at most the threshold $w$, and to the far zone otherwise (Figure~\ref{fig:regions}c). Because the distance is a real number, $w$ does not have to be an integer.
The masks in Figure~\ref{fig:regions} represent the cropped field of view used for the near/far and velocity analyses. The outermost regions on the left and right sides of the original microfluidic design were excluded to keep the analysis focused on the porous pillar array and to ensure a consistent analysis window across all frames.

The near-zone width was selected by examining how far the influence of the pillar surface extends into the surrounding flow, rather than by choosing an arbitrary geometric distance. This follows the classical fluid-mechanics concept of boundary-layer thickness, where the extent of the wall-affected region is determined from the recovery of velocity away from a no-slip surface \citep{SchlichtingGersten2017}. In the present pore geometry, however, a single uniform free-stream velocity cannot be defined because the velocity varies throughout the interconnected pore space. As the reference for recovered flow, we therefore used the first local maximum of the mean velocity with increasing distance from the pillar surface.

\begin{figure}[!htbp]
\centering
\fbox{%
\begin{minipage}{0.8\columnwidth}
\centering
\figorbox{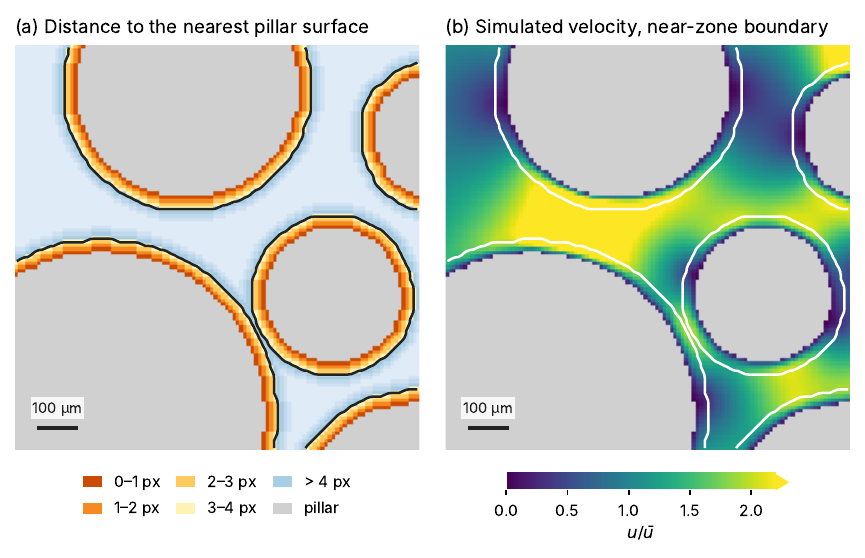}{0.95\columnwidth}
\captionof{figure}{Definition of the near zone for \textit{Quasi-2D-2}, shown for a detail of the pore geometry. a) Distance of each pore pixel to the nearest pillar surface in bands of 1~pixel (0--4~pixel in orange, more than 4~pixel in blue, pillars in gray). The black line marks the near-zone boundary at 4~pixel. b) Simulated velocity in the same detail, normalized by the mean velocity $\bar{u}$ in the pore space, with the near-zone boundary in white.}
\label{fig:nearzone_definition}
\end{minipage}%
}
\end{figure}

\begin{figure*}[htbp!]
\centering
\fbox{%
\begin{minipage}{0.97\textwidth}
\centering
\figorbox{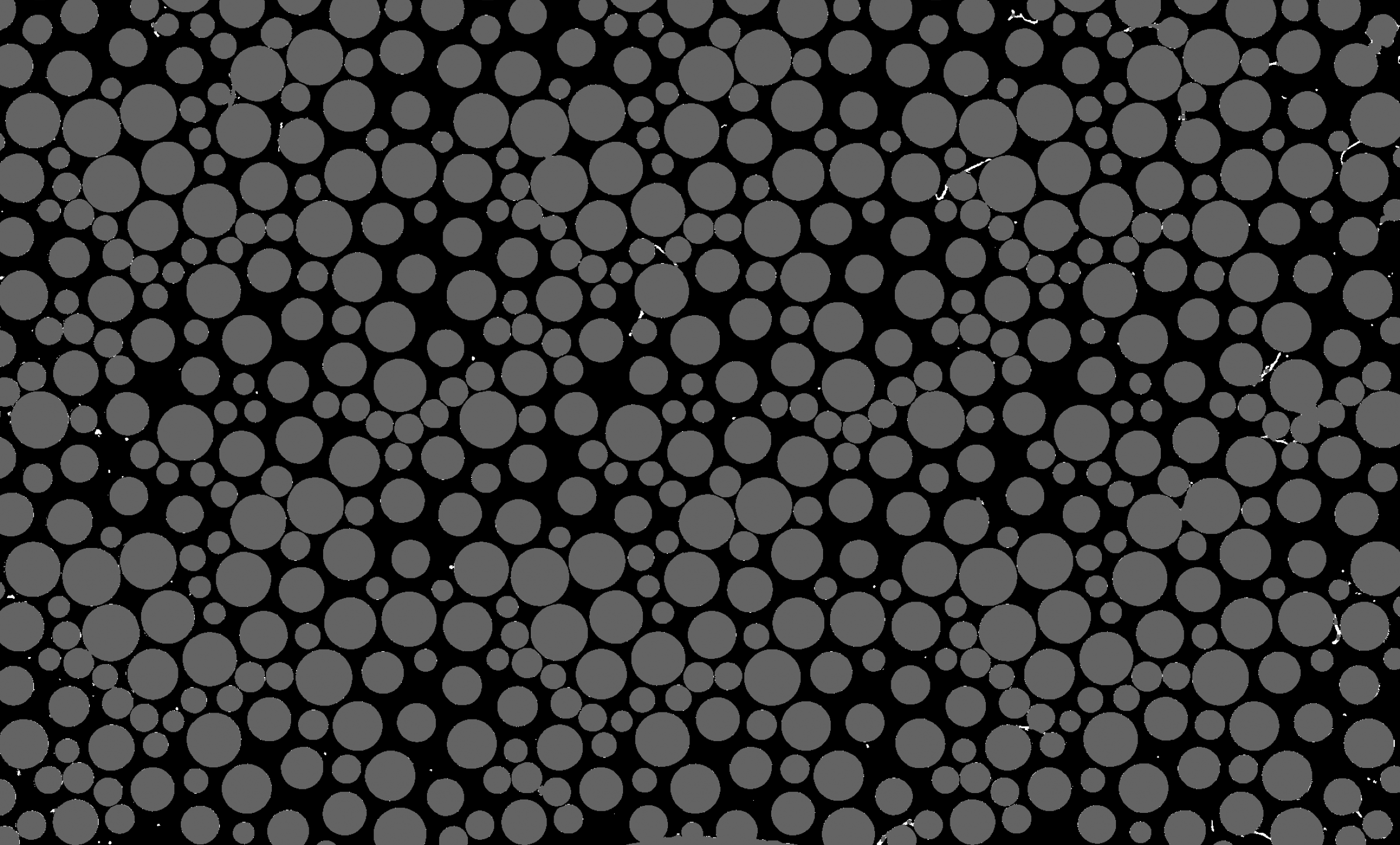}{0.47\textwidth}\hfill
\figorbox{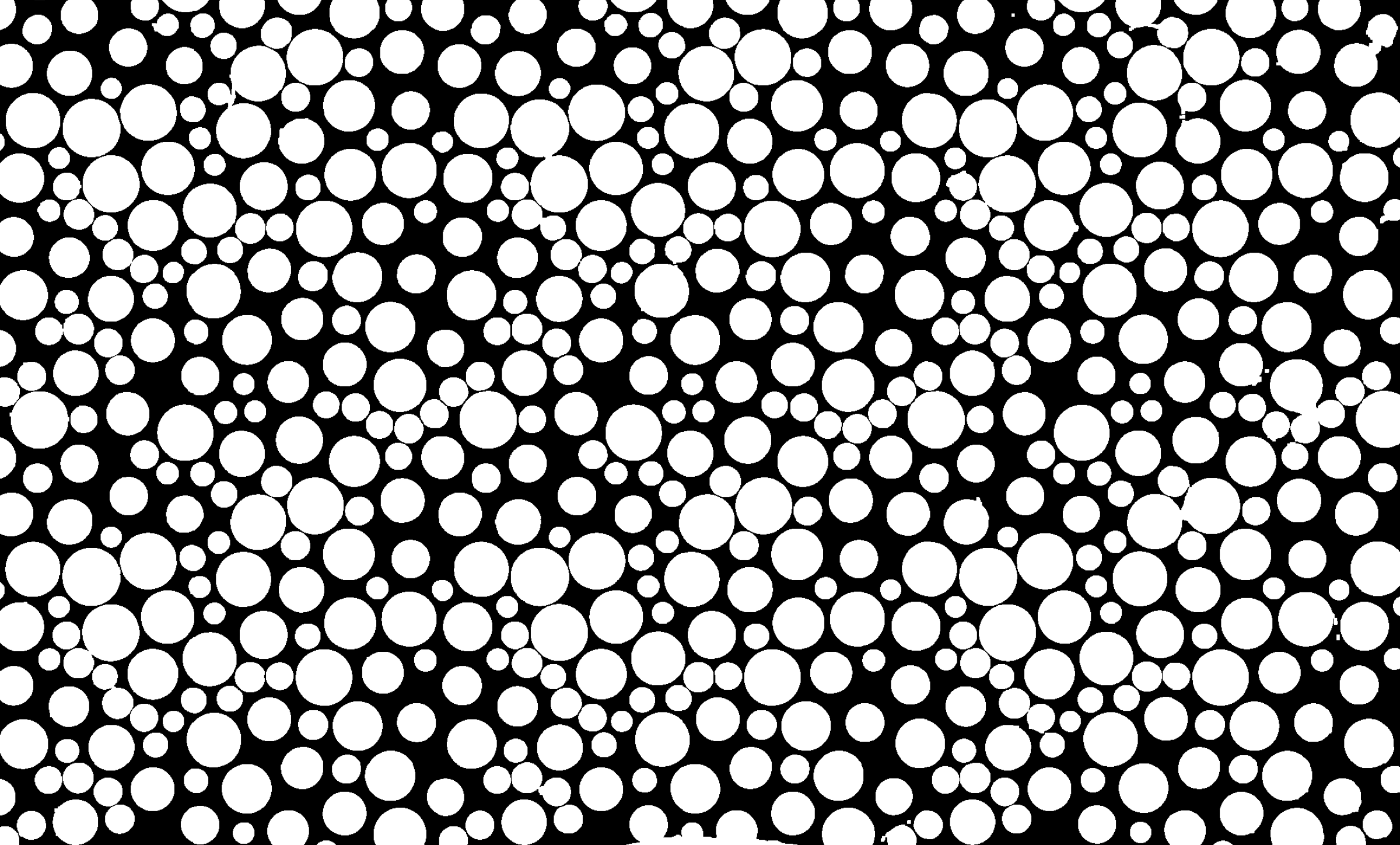}{0.47\textwidth}\\[4pt]
\figorbox{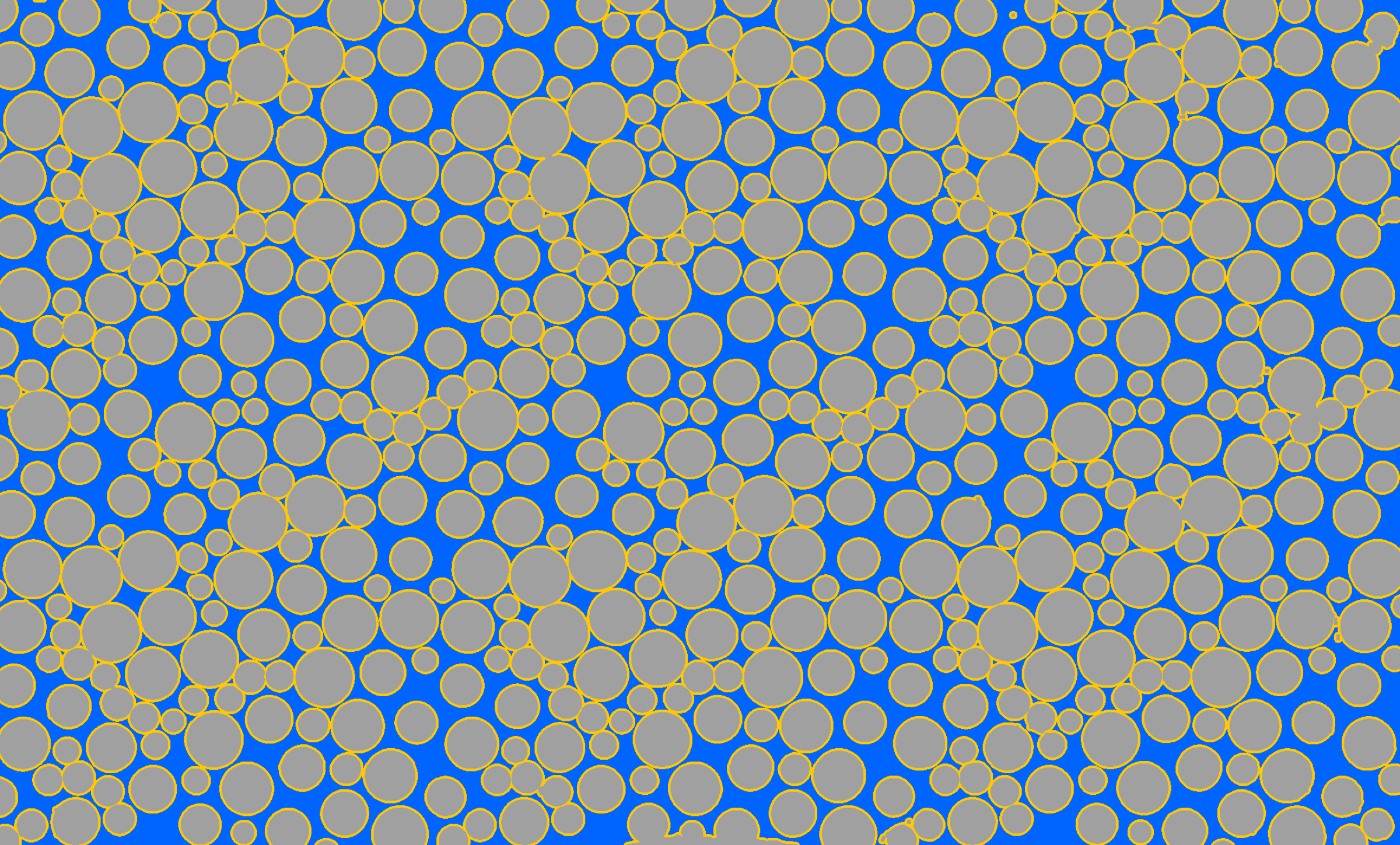}{0.47\textwidth}\hfill
\figorbox{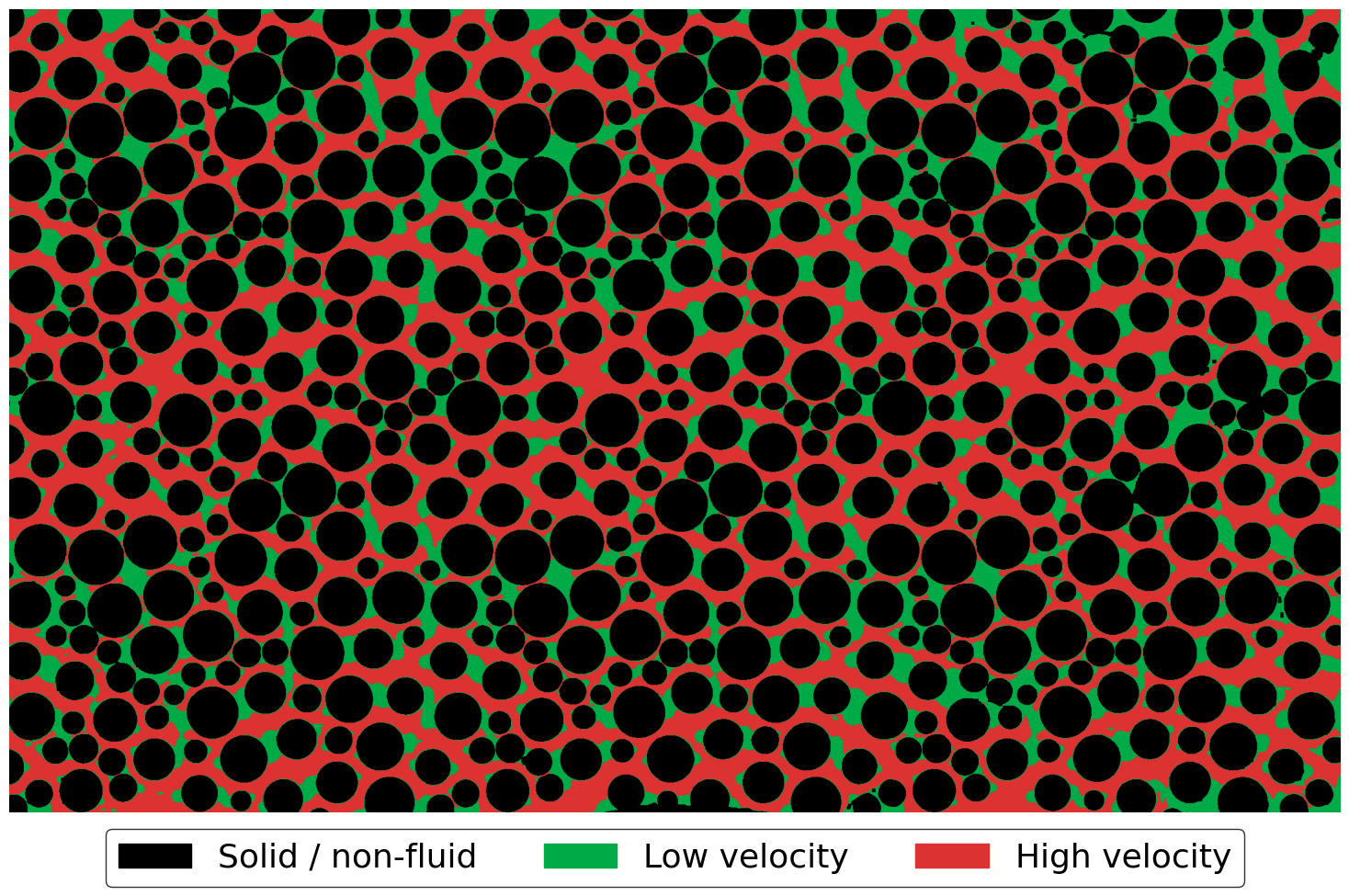}{0.47\textwidth}
\captionof{figure}{Region definitions for \textit{Quasi-2D-2}.
a) Reference image.
b) Pillar mask.
c) Near (yellow) and far (blue) zones for $w=4$\,pixel.
d) Low- and high-velocity regions for scenario C ($f=0.797$)
from the scaled simulated velocity field.}
\label{fig:regions}
\end{minipage}%
}
\end{figure*}

To find this reference, we used the simulated flow field described in Section~\ref{sec:vel}. For the representative \textit{Quasi-2D-2} experiment, we averaged the velocity over all pore pixels that lie at the same distance from their nearest pillar surface, in distance bands of 1~pixel (Figure~\ref{fig:nearzone_definition}a). The mean velocity is strongly reduced right at the pillar surfaces and increases with distance until it reaches a local maximum (Figure~S2 in the Supplementary Material (SM)). We took the distance at which the mean velocity first reaches 95\% of this maximum as the width of the near zone. This level is reached within the 3--4~pixel band, so we chose its upper limit, 4~pixel ($\sim$36~\si{\micro\metre}), as the near-zone width. Figure~\ref{fig:nearzone_definition}b shows the resulting near-zone boundary together with the simulated velocity field. The near zone covers about 34.0\% of the total pore area of \textit{Quasi-2D-2}, and the far zone covers the remaining 66.0\%. The five widths tested (1.5--7\,pixel) correspond to scenarios A--E (Table~\ref{tab:vel_scenarios}); the 4\,pixel width is scenario C.

The influence of this threshold was further examined in a sensitivity analysis for near-zone widths from 1.5 to 7\,pixel (Figure~S3a in the SM).

\subsubsection{Low- and high-velocity regions}
\label{sec:vel}
  
The precipitation distribution was compared with the local velocity field to determine whether precipitation occurred preferentially in low- or high-velocity regions.

A pore-scale flow simulation was performed using the initial pillar geometry prior to precipitation. The simulated pressure and velocity fields were obtained on a staggered grid and subsequently interpolated onto the cell centers of a regular two-dimensional grid. Owing to the linearity of the governing pseudo-3D Stokes equations, the simulation was performed for an arbitrary inlet-to-outlet pressure difference. The resulting velocity field and pressure differences were subsequently scaled such that the spatially averaged streamwise velocity over the entire porous domain (including the solid regions) matched the experimental Darcy velocity of 0.024\,mm/s, corresponding to a flow rate of 0.6\,$\mu$L/min during the final flow step. The scaled pressure and velocity fields were used in the subsequent analyses, while the velocity magnitude was used to define the low- and high-velocity regions.

Figure~S1 in the SM shows the scaled velocity magnitude and relative pressure field of \textit{Quasi-2D-2} as an example of the reference simulation. The velocity was not uniform across the pillar array. Higher velocities occurred mainly in the narrow space between pillars, whereas lower velocities were observed near the pillar surfaces and in less connected parts of the pore space. The relative pressure decreased gradually along the flow direction, as expected for pressure-driven flow through the microfluidic porous medium.

Based on this simulated velocity field, the pore space was divided into low- and high-velocity regions. To examine whether the results depended on the size of the low-velocity region, five threshold scenarios (A--E) were considered (Table~\ref{tab:vel_scenarios}). These scenarios correspond to the five near-zone widths used in the near--far analysis (1.5, 3, 4, 5.7, and 7\,pixel). For each scenario, the velocity threshold was determined as

\begin{equation}
v_{\mathrm{th}} = f\,\tilde{v},
\end{equation}
where $\tilde{v}$ is the median seepage velocity and $f$ is an experiment-specific threshold factor. The value of $f$ was adjusted so that the fraction of the fluid area classified as low velocity matched the near-pillar area fraction obtained independently from the corresponding near-zone width. Thus, classifications by distance and by velocity were compared at approximately equal area fractions.

Scenario~C, corresponding to the 4~pixel near-zone width used in the main near--far analysis, was selected for the main low--high velocity analysis. Area matching ensures a consistent comparison, while the near-pillar and low-velocity regions are defined independently based on distance from pillar surfaces and the simulated velocity field, respectively. Scenarios~A, B, D, and E were used to evaluate the sensitivity of the results to the size of the low-velocity region. The resulting sensitivity analysis is shown in Figure~S3b in the SM.

The resulting threshold factors and low-velocity area fractions are summarized in Table~\ref{tab:vel_scenarios}. For instance, in Scenario~C, \textit{Quasi-2D-2} had a threshold factor of $f=0.797$, giving a low-velocity area fraction of 34.0\% (Figure~\ref{fig:single_pillar_regions}). The reported fractions are derived from the segmented images and therefore depend on the imaging and segmentation.

Low velocities occur close to the pillar surfaces, so the near zone and the low-velocity region are expected to overlap even though they are defined independently of each other. To check how far the two analyses describe the same preference, we report the share of the low-velocity region that lies inside the near zone and compare it with the fraction of the pore area covered by the near zone, which is the share expected if the two regions were placed independently of each other.

\begin{table}
\tbl{Threshold factor $f$ and resulting low-velocity area
(percentage of the fluid area) for \textit{Quasi-2D-2}
in the five scenarios A--E. The factor $f$ is applied
to the median seepage velocity of the experiment,
and the low-velocity area was matched to the near-pillar
area fraction obtained at the corresponding near-zone width.
The width is a threshold on the Euclidean distance
to the nearest pillar and need not be an integer.
\label{tab:vel_scenarios}}
{\footnotesize
\begin{tabular}{@{}c c c c@{}}
\rowrule
\TCH\textbf{Scenario} &
\textbf{Near-zone width (pixel)} &
$\boldsymbol{f}$ &
\textbf{Low-velocity area (\%)}\\
\rowrule
A & 1.5 & 0.346 & 12.6\\
B & 3 & 0.650 & 26.8\\
\textbf{C} & \textbf{4} & \textbf{0.797} & \textbf{34.0}\\
D & 5.7 & 1.043 & 47.9\\
E & 7 & 1.242 & 58.0\\
\rowrule
\end{tabular}}
\end{table}

\subsubsection{Evolving velocity regions during precipitation}
\label{evolving}
In addition to the reference velocity field, we examined the evolution of the flow classification during precipitation using time-resolved simulations (Section~\ref{sec:sim}). For selected frames, flow fields were resolved as checkpoints representing the evolution of the pore space as precipitation developed. The flow field was re-solved at each checkpoint, and the resulting velocity fields were scaled to the corresponding experimental flow conditions.

At each checkpoint, the remaining pore space was reclassified into low- and high-velocity regions using the same threshold factor as in the initial analysis, but with the median velocity recalculated for each checkpoint. The area fractions of the low-velocity region, the high-velocity region (both without precipitate) and the precipitate were calculated relative to the initial pore area, and their evolution was used to evaluate how the relative extent of the regions changed as precipitation progressed.

The incremental index (Section~\ref{sec:jacobs}) was then calculated separately for each window between two checkpoints. In each window, only the precipitate that formed since the last checkpoint was counted, and it was compared with the low-velocity share of the pore area that was still open at that checkpoint. For comparison, the same incremental calculation was also performed with the initial, fixed regions.

\subsection{Shear stress}
\label{sec:shear}
Velocity and shear stress can vary differently within porous media \citep{BergVanWunnik2017}. We therefore also calculated the shear stress from the same scaled reference velocity field (Section~\ref{sec:vel}). We used the in-plane shear stress $\tau=2\mu|e|$, where $|e|$ is the magnitude of the two-dimensional rate-of-strain tensor \citep{BergVanWunnik2017} and $\mu$ is the dynamic viscosity, and compared it with the wall shear stress on the top and bottom plates of the cell. Details and maps are given in Section~S7 in the SM.

\begin{figure}[htbp]
\centering
\fbox{%
\begin{minipage}{0.5\columnwidth}
\centering
\figorbox{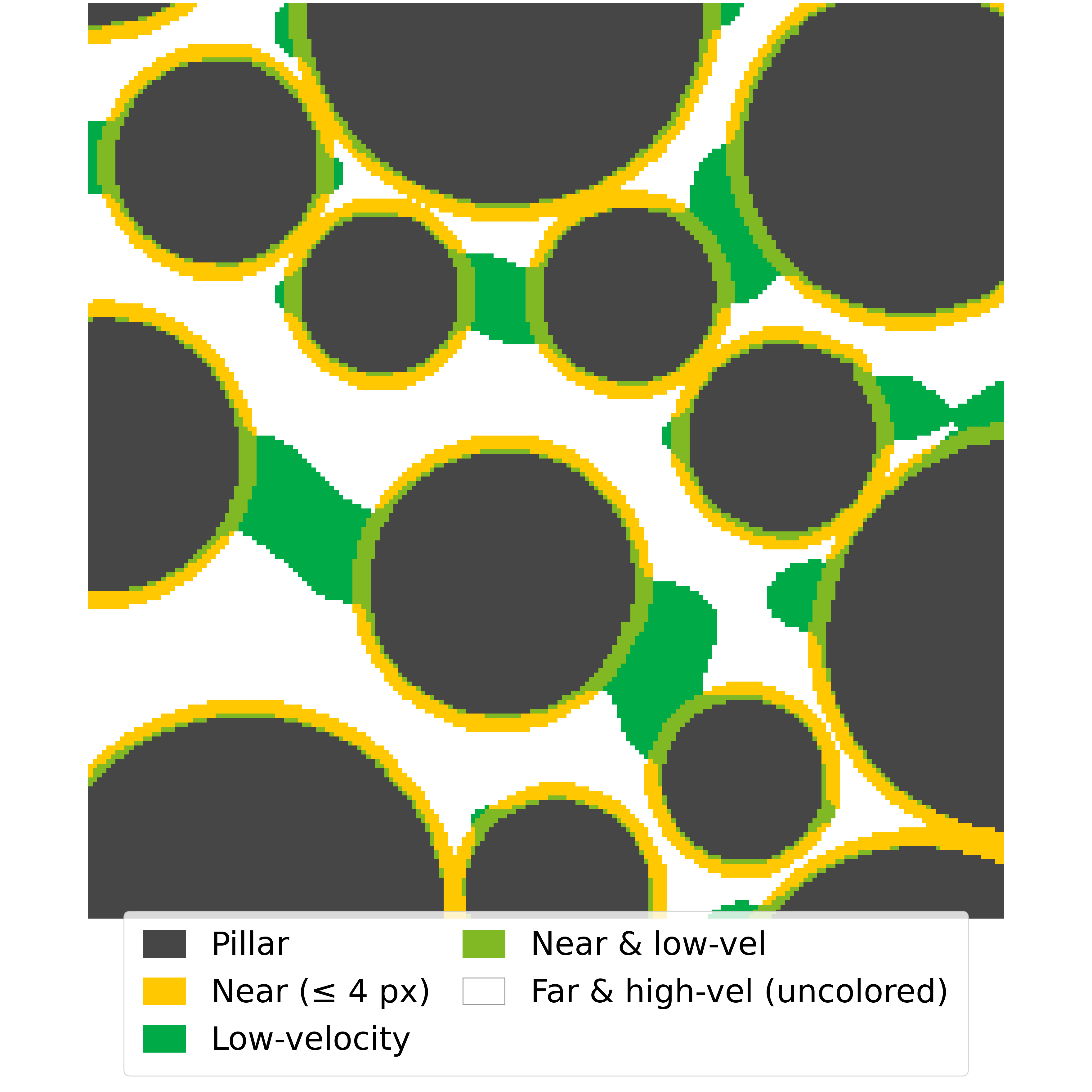}{0.70\columnwidth}
\captionof{figure}{Near zone and low-velocity region around a single pillar in \textit{Quasi-2D-2} (scenario C). Both partitions cover the same fraction of the pore area but are defined independently.}
\label{fig:single_pillar_regions}
\end{minipage}%
}
\end{figure}

\subsection{Preference index}
\label{sec:jacobs}
Precipitate was analyzed for each time frame. Each precipitate pixel in the segmented image was classified as lying in either the near- or the far-pillar region. Frames without any precipitate were excluded, because $f_{\mathrm{precip,near}}$ is undefined in that case.

For each image frame, a cumulative preference value was calculated from all precipitate accumulated up to that frame, to assess whether precipitation occurred mainly near the pillars or farther away. A direct comparison of the amount of precipitate in the near- and far-pillar regions would not be appropriate because the two regions do not occupy the same area. The analysis was therefore based on the fraction of precipitation observed in each region relative to the corresponding available area.

First, the fraction of all precipitate pixels located in the near-pillar region was calculated as
\begin{equation}
f_{\mathrm{precip,near}}(t)
=
\frac{A_{\mathrm{precip,near}}(t)}
{A_{\mathrm{precip,near}}(t)+A_{\mathrm{precip,far}}(t)},
\label{eq:precip_near_fraction}
\end{equation}
where $A_{\mathrm{precip,near}}(t)$ and $A_{\mathrm{precip,far}}(t)$ denote the precipitate areas within the near- and far-pillar regions at time $t$, respectively.

The fraction of the available pore area belonging to the near-pillar region was calculated separately as
\begin{equation}
f_{\mathrm{area,near}}
=
\frac{A_{\mathrm{near}}}
{A_{\mathrm{near}}+A_{\mathrm{far}}},
\label{eq:near_area_fraction}
\end{equation}
where $A_{\mathrm{near}}$ and $A_{\mathrm{far}}$ represent the areas of the near- and far-pillar regions in pixels, respectively.

Jacobs' selectivity index \citep{Jacobs1974} was used to measure precipitation preference by accounting for both the observed precipitate distribution and the available area in each region. Jacobs' index was originally developed in ecology to describe whether a resource is used more or less often than would be expected from its availability. For example, consider a cat choosing between two food sources, fish and chicken. If fish represents only 20\,\% of the available food but accounts for 60\,\% of what the cat eats, this indicates a preference for fish relative to its availability. Here, the same principle is applied to precipitation: the near-pillar region takes the role of the fish, and the far-pillar region that of the chicken. The fraction of precipitation found near the pillars is compared with the fraction of the available pore area represented by the near-pillar region. The index is defined as
\begin{equation}
D(t)
=
\frac{
f_{\mathrm{precip,near}}(t)-f_{\mathrm{area,near}}
}{
f_{\mathrm{precip,near}}(t)
+
f_{\mathrm{area,near}}
-
2\,f_{\mathrm{precip,near}}(t)\,f_{\mathrm{area,near}}
},
\label{eq:jacobs_d}
\end{equation}
where $D(t)$ is dimensionless and bounded between $-1$ and $+1$. The numerator is the difference between the observed precipitation fraction in the near-pillar region and the fraction expected if precipitation were distributed in proportion to the available area, with no spatial preference. Positive $D(t)$ values therefore indicate preferential precipitation in the near-pillar region, negative values indicate preferential precipitation in the far-pillar region, and $D(t)=0$ represents no spatial preference. The limiting values $D(t)=+1$ and $D(t)=-1$ correspond to all detected precipitation occurring in the near- and far-pillar regions, respectively. 

\paragraph{Velocity regions.} The velocity preference was calculated by replacing the near- and far-pillar regions in the previous analysis with the low- and high-velocity regions (corresponding to fish and chicken in the earlier example), respectively. The fraction of the total precipitation located in the low-velocity region was compared with the fraction of the free-flow area occupied by that region, and the resulting difference was normalized in the same way as for the near--far pillar preference. 

\paragraph{Connected-cluster variant.} 
A variant of the near--far comparison treats precipitates as connected clusters rather than individual pixels. This analysis accounts for precipitates that originate in the near-pillar region but extend beyond the 4-pixel boundary, or continue to grow from existing near-zone precipitation. Here, if a connected precipitate cluster develops into the far region while remaining connected to the near zone, the entire cluster is assigned to the near zone. This approach was used only up to a precipitate fraction of approximately 27\,\% of the free-flow area, because at later stages precipitates formed in the far region increasingly become connected to near-zone precipitates and the method may become misleading.

\paragraph{Incremental variant.}
The cumulative index above compares all precipitate that has formed so far with the initial pore area. It therefore does not show where and how the precipitate formed most recently. We therefore also calculated an incremental near--far index from newly formed precipitate over successive intervals of 5 percentage points of the initial pore area, such as from 10\,\% to 15\,\% filling. These intervals are based on precipitate amount rather than time. New precipitate was identified as the pixels occupied at the end of each interval but not at its beginning. Its distribution between the near and far zones was then compared with the available pore area at the start of the interval, excluding areas already occupied by precipitate. This allows us to assess whether new precipitation preferentially occurs near the pillars. Further details and results are provided in Section~S8.

\section{Application example}
\label{sec:application}

\subsection{Experiment}

We illustrate the workflow with the EICP experiment \textit{Quasi-2D-2}, which was reported by~\cite{Weinhardt2022}. The glass flow cell has a rectangular pillar array of 20.5\,mm $\times$ 11.9\,mm with circular pillars of 0.2 to 0.7\,mm diameter, a height of 0.035\,mm, a porosity of 0.6, and a pore volume of 5.12\,$\mu$L. A solution of calcium chloride dihydrate and urea (0.333\,mol/L each) and a solution of urease extracted from jack-bean meal were injected with separate syringe pumps and mixed in a T-junction shortly before the inlet. The flow rate was reduced by half whenever the monitored pressure reached the upper limit of the sensor, resulting in a stepwise decrease from 2.4 to 1.2 and 0.6\,$\mu$L/min (Darcy velocities of 0.096, 0.048, and 0.024\,mm/s, corresponding to mean pore velocities of 0.16, 0.08, and 0.04\,mm/s; $\textit{Re}=8.4\times10^{-4}$ to $3\times10^{-3}$, $\textit{Pe}=1$ to 4). The experiment lasted 27.0\,h, and the pixel size was 8.96\,$\mu$m. Details of the experiment are given in \citet{Weinhardt2022}.

\subsection{Results}
   \label{sec:results}

We used the 4\,pixel near zone and the velocity scenario C (Table~\ref{tab:vel_scenarios}), so that the near zone and the low-velocity region each cover about 34.0\,\% of the pore area. The results are shown in Figures~\ref{fig:application} and~\ref{fig:timeres}. Varying the near-zone width between 1.5 and 7\,pixel, or the low-velocity area between 12.6 and 58.0\,\% of the pore area, changed the magnitude of $D$ but not its decrease over the course of the experiment (Figure~S3 in the SM).

\begin{figure*}[htbp!]
\centering
\fbox{%
\begin{minipage}{0.85\textwidth}
\centering
\figorbox{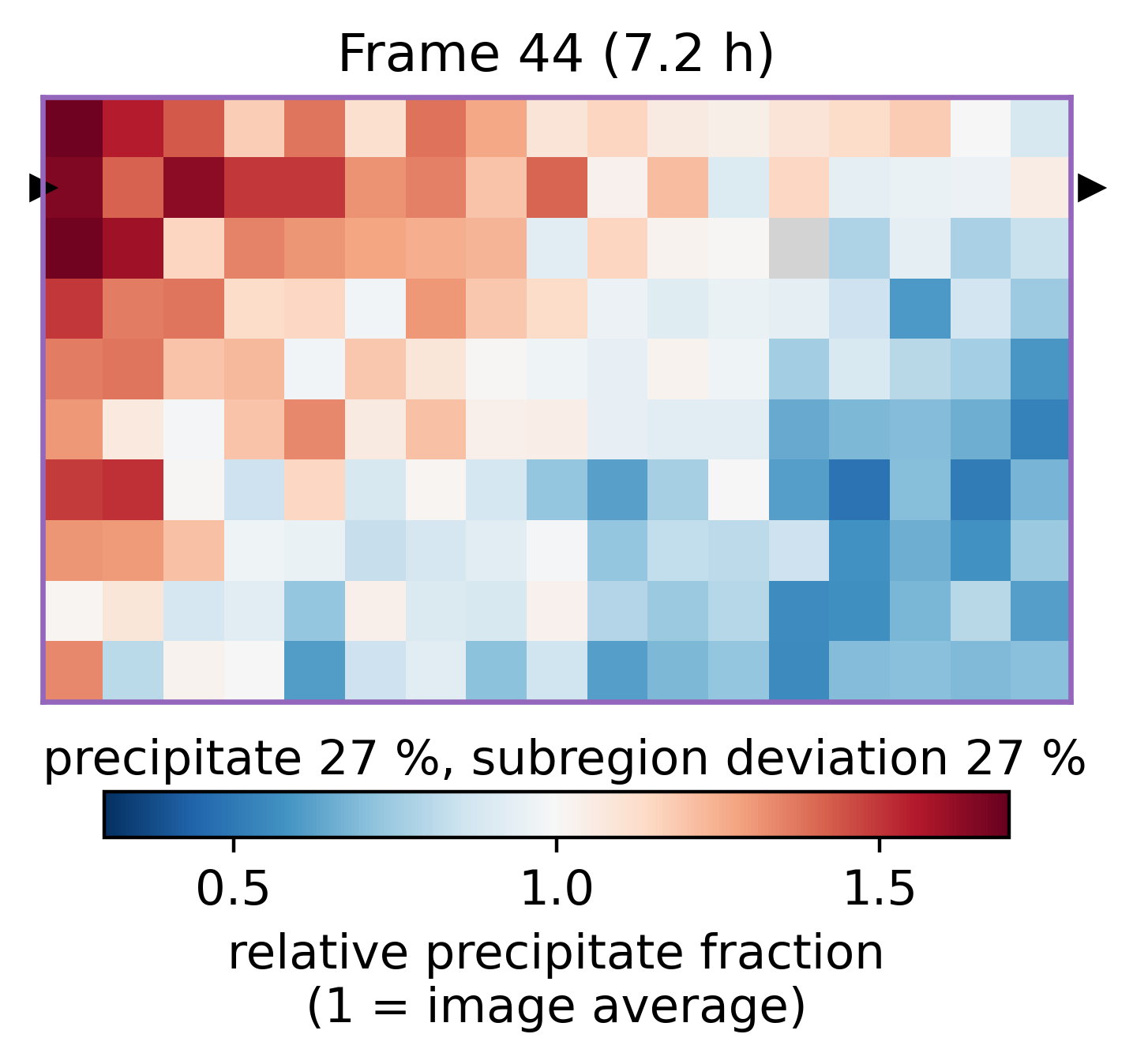}{0.47\textwidth}\hfill
\figorbox{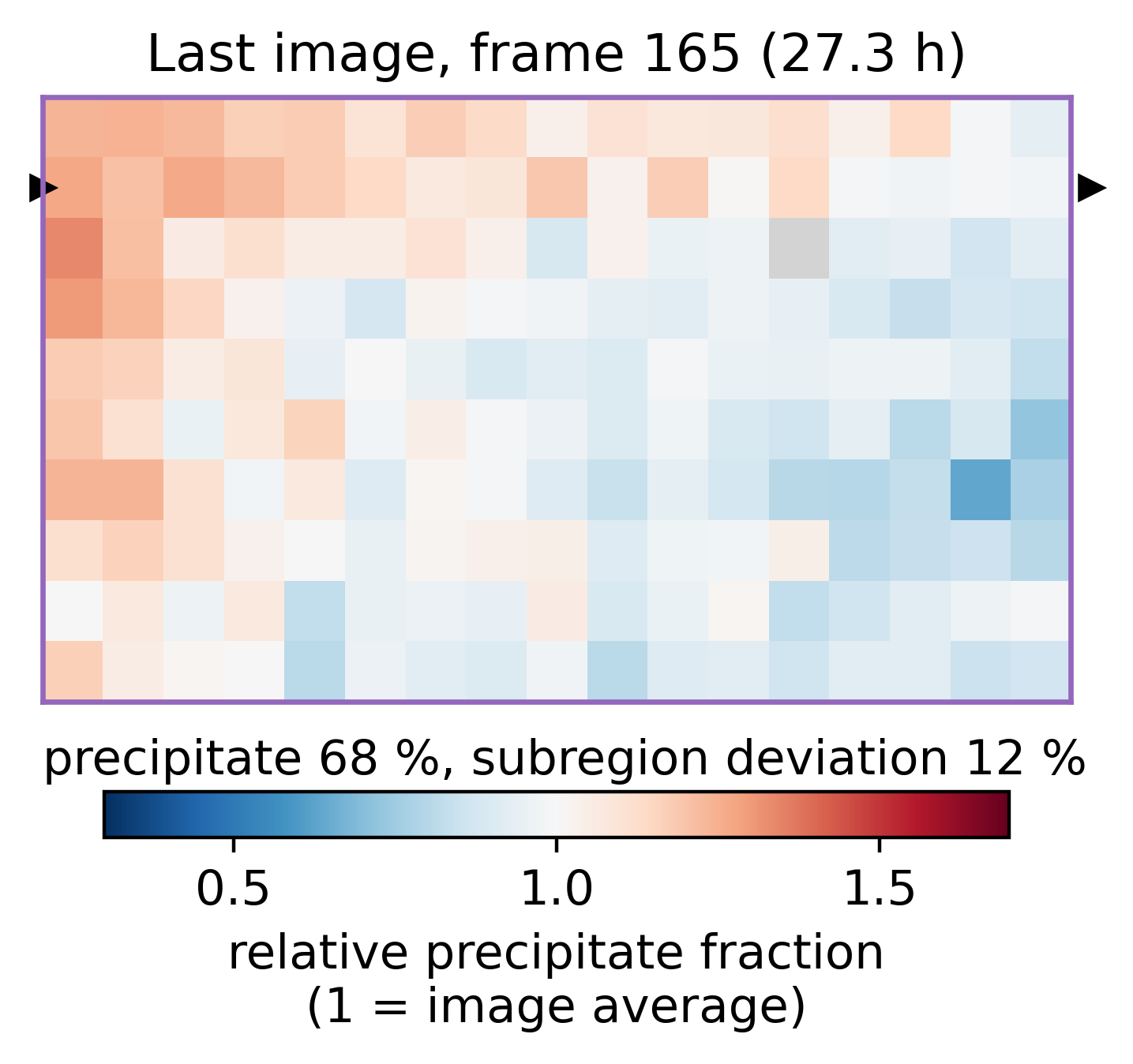}{0.47\textwidth}
\captionof{figure}{Distribution of the precipitate across the porous domain for \textit{Quasi-2D-2}. Relative precipitate fraction of the pore space in subregions of $128\times128$\,pixel a) at a precipitate fraction of 27\,\% of the pore space and b) in the last image (67.7\,\% precipitate). Red subregions contain much more precipitate than the average, subregions close to white contain about the average amount, and blue subregions contain much less than the average.}
\label{fig:distribution_maps}
\end{minipage}%
}
\end{figure*}

\begin{figure*}[htbp!]
\centering
\fbox{%
\begin{minipage}{0.90\textwidth}
\centering
\figorbox{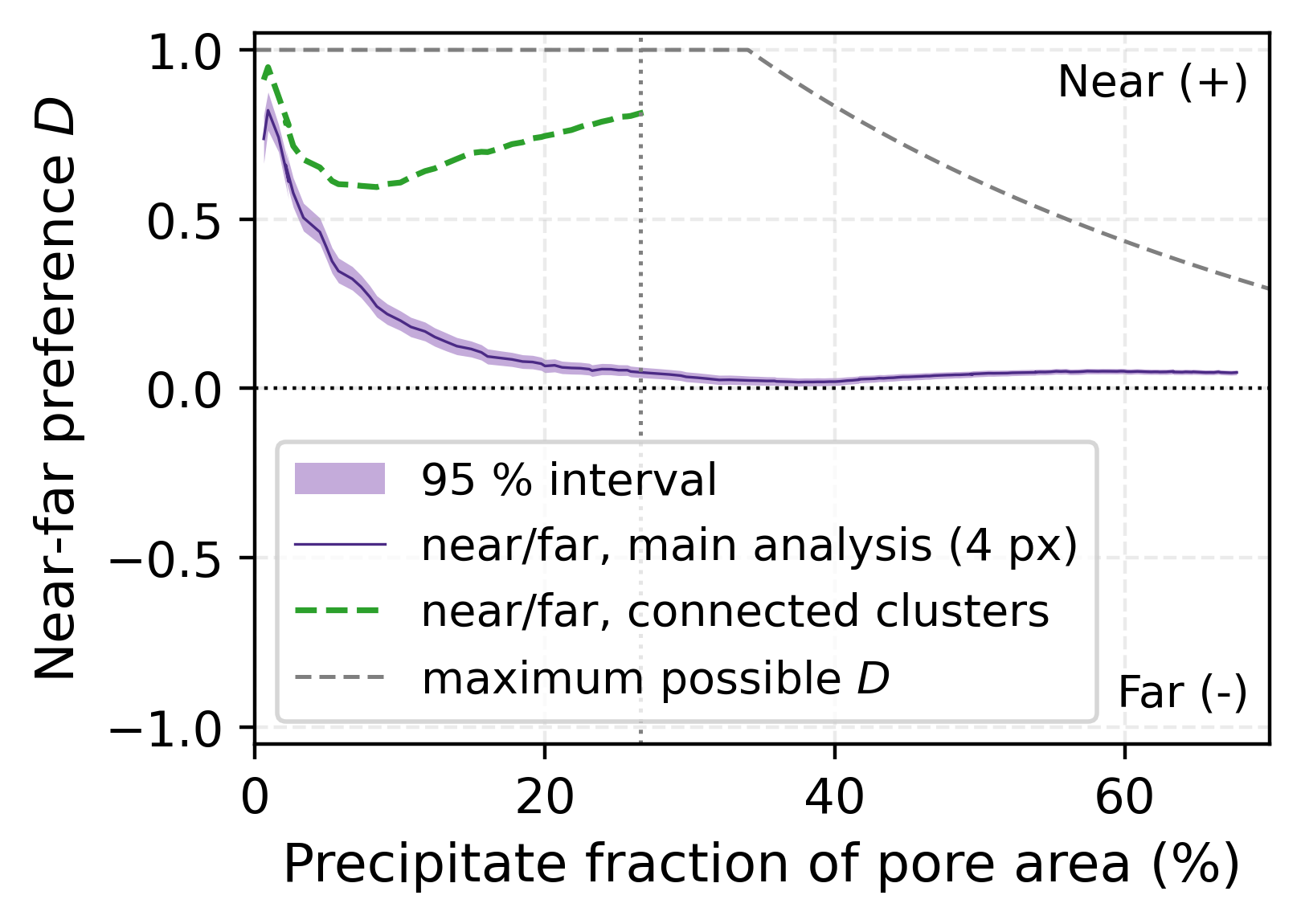}{0.47\textwidth}\hfill
\figorbox{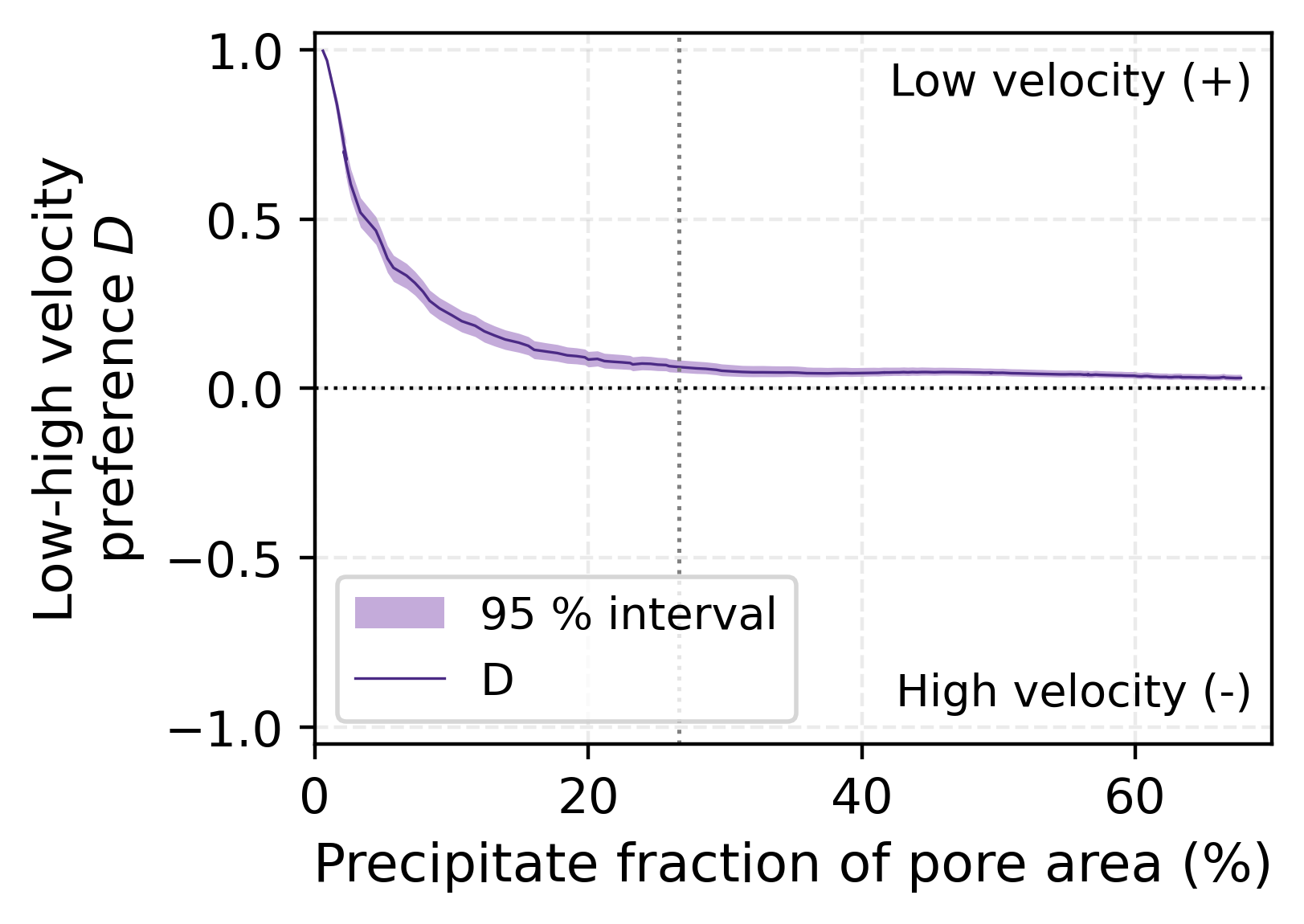}{0.47\textwidth}
\captionof{figure}{Application of the framework to \textit{Quasi-2D-2}: the cumulative Jacobs' selectivity index $D$ as a function of the precipitate fraction of the pore area. a) Near/far preference ($w=4$\,pixel), with the pixel-based classification (solid line) and the connected-cluster variant (green dashed line; shown up to 27\,\% precipitate). The grey dashed line is the maximum possible $D$ (see Section~\ref{sec:lims}). b) Low/high-velocity preference (scenario C). Positive $D$ indicates preferential precipitation in the near or low-velocity region, respectively. The shaded band is the 95\,\% spatial block-bootstrap interval of $D$, which is described in the SM (Section~S6). The vertical dotted line marks a precipitate fraction of 27\,\%.}
\label{fig:application}
\end{minipage}%
}
\end{figure*}

\begin{figure*}[htbp!]
\centering
\fbox{%
\begin{minipage}{0.97\textwidth}
\centering
\figorbox{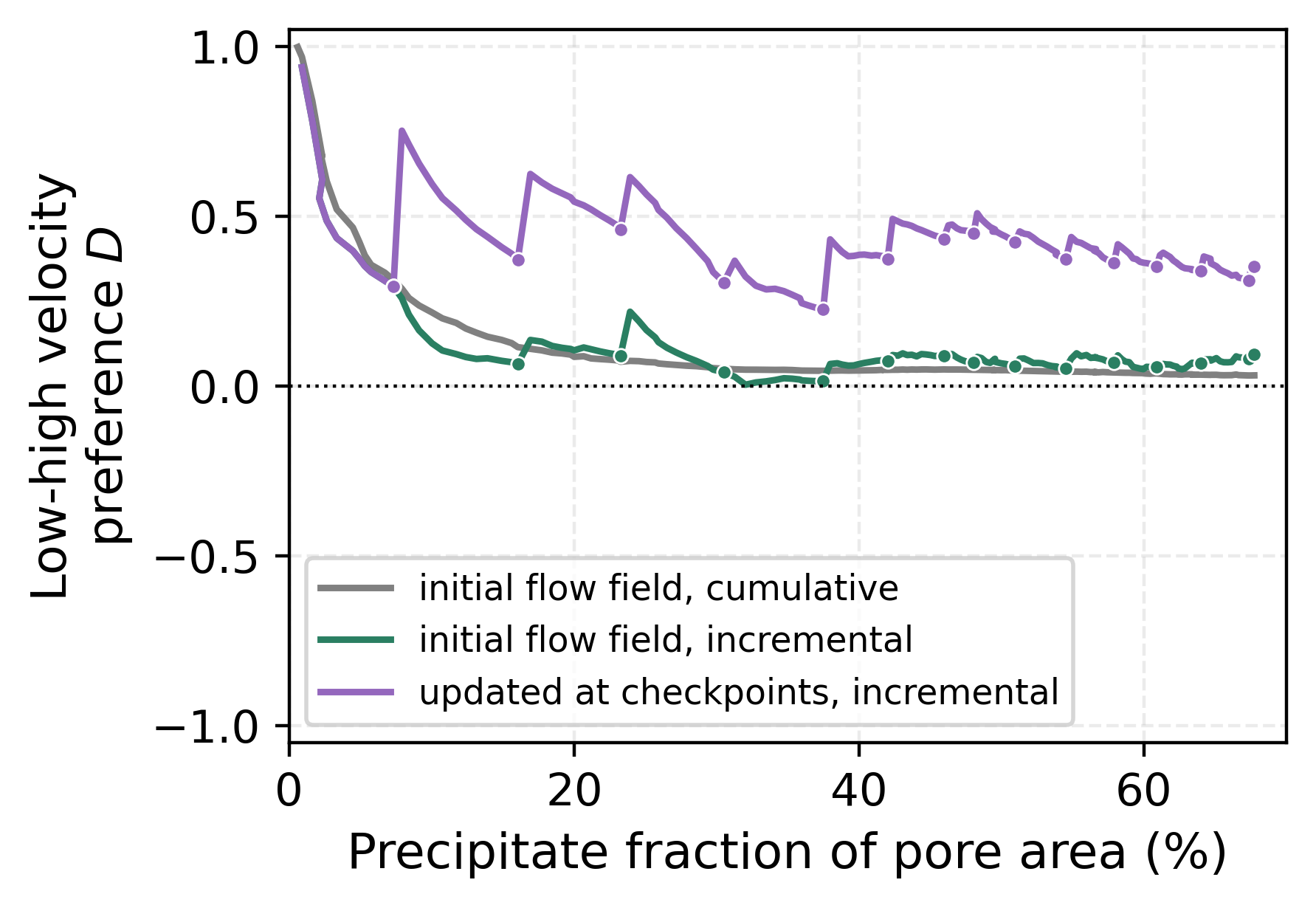}{0.47\textwidth}\hfill
\figorbox{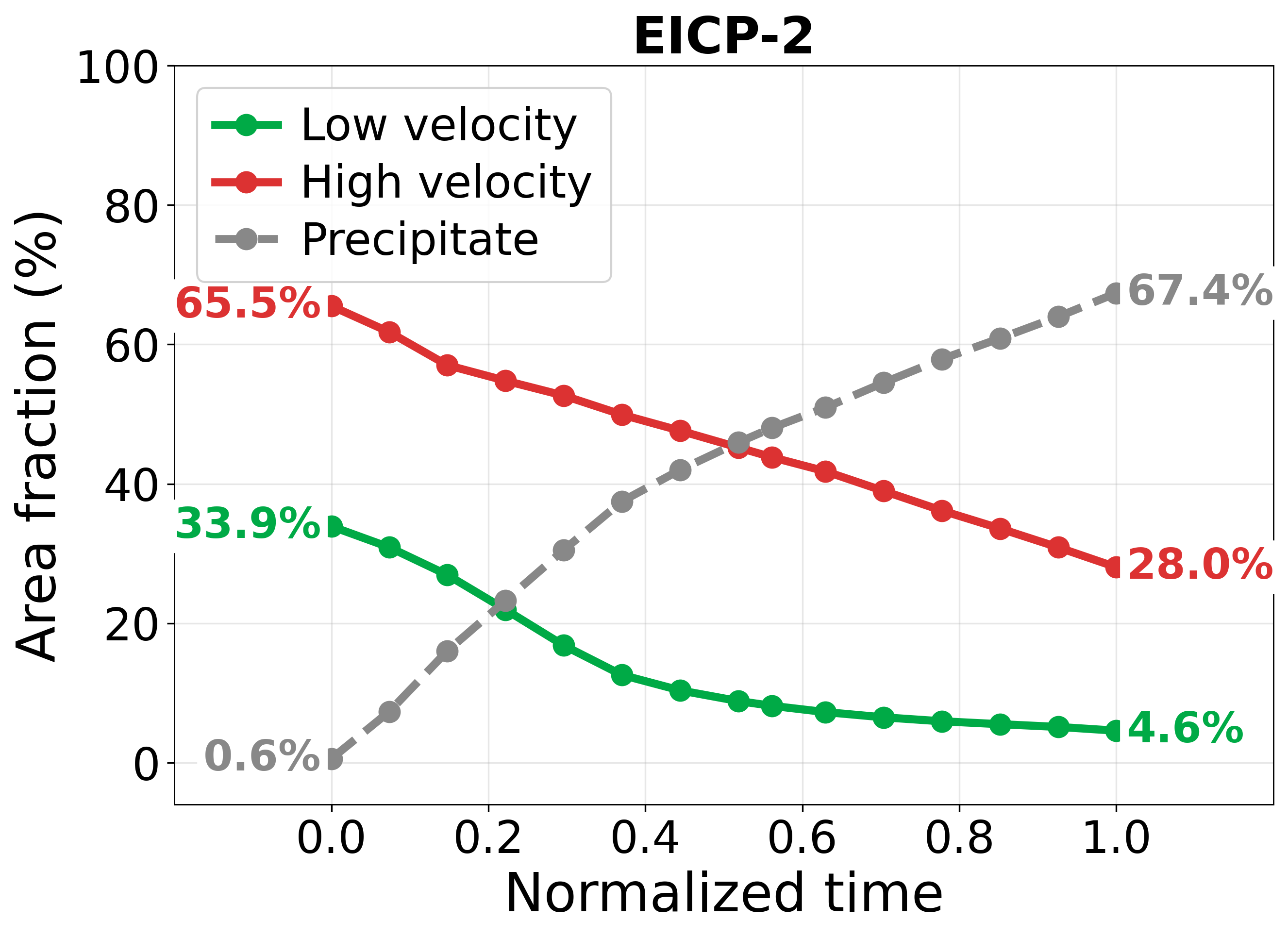}{0.47\textwidth}
\captionof{figure}{Updating the velocity regions during precipitation for \textit{Quasi-2D-2}. a) Low--high velocity preference $D$: cumulative $D$ for the initial flow field (grey), incremental $D$ per window for the initial flow field (green), and incremental $D$ per window for regions updated at the checkpoints (purple). Dots mark the checkpoints. b) Area fractions (\%) of the low- and high-velocity regions and of the precipitate over time, relative to the initial pore area. }
\label{fig:timeres}
\end{minipage}%
}
\end{figure*}

\paragraph{Distribution across the porous domain.} Figure~\ref{fig:distribution_maps}a shows the relative precipitate fraction of each subregion of \textit{Quasi-2D-2} at a precipitate fraction of 27\,\% of the pore space, that is, the precipitate fraction of the subregion divided by the average of all subregions in the same image. At this stage, the distribution is not homogeneous: the subregion deviation is 27\,\%. The precipitate is concentrated close to the inlet, where the relative precipitate fraction is about 1.3 to 1.4, and decreases to about 0.7 towards the outlet (Figure~S5b in the SM). As precipitation progresses, the distribution becomes more homogeneous: in the last image (67.7\,\% precipitate), the subregion deviation has decreased to 12.5\,\% (Figure~\ref{fig:distribution_maps}b and Figure~S5a), and the relative precipitate fraction varies only between about 1.2 at the inlet and 0.9 at the outlet (Figure~S5b). The near--far and velocity indices below are calculated for the whole device and therefore average over this variation along the flow direction.

\paragraph{Near and far zones.} $D$ is clearly positive in the early stage, that is, the precipitate is concentrated in the near zone. It reaches a maximum of 0.82 during the first 10\,min, when only 0.9\,\% of the pore space is covered by precipitate and about 84\,\% of the precipitate lies in the near zone, which covers 34\,\% of the pore area. As the precipitate fraction increases, $D$ decreases gradually towards zero and reaches 0.05 at the end of the experiment (Figure~\ref{fig:application}a), so that the precipitate is then distributed almost in proportion to the available area. This decrease is not caused by the maximum possible $D$ (grey dashed line), which is 1 up to a precipitate fraction of 34\,\% and falls only afterwards (Section~\ref{sec:lims}), when $D$ is already close to zero.

In the connected-cluster approach, clusters in contact with the near zone are assigned to it as a whole, even if they extend into the far zone. The resulting $D$ stays between about 0.6 and 0.8 up to 27\,\% precipitate, whereas the pixel-based analysis gives $D\approx0.04$ (Figure~\ref{fig:application}a). This suggests that precipitates grow on existing deposits and extend beyond the near-zone boundary. The incremental analysis (Section~S8, Figure~S8) supports this: new precipitate is concentrated in the near zone only in the first interval of 5 percentage points ($D=0.34$), and afterwards it is spread roughly in proportion to the open pore area ($D$ between about $-0.03$ and $0.14$), mostly by growth of existing precipitate (81 to 99\,\% of the new precipitate). The decrease of $D$ is also not caused by a filled near zone: at 27\,\% precipitate, the near zone is only about 29\,\% filled and the far zone about 26\,\%.

\paragraph{Low and high velocity.} During the first stage of \textit{Quasi-2D-2}, the precipitate is concentrated in the low-velocity zone, as indicated by the positive values of $D$. The first image (0.6\,\% precipitate, so very few precipitate pixels) has a $D$ value of 0.997: about 99.7\,\% of the precipitate was located in the low-velocity zone, which covers 34\,\% of the pore area. As precipitation progresses, $D$ decreases gradually from 0.997 to 0.03 at the end of the experiment (Figure~\ref{fig:application}b), indicating that the precipitate is then distributed almost in proportion to the area of the two regions.

The near--far and the low/high-velocity partitions each cover about one third of the pore area (34.0\,\%) and are defined independently of each other. They are not spatially independent, however, because low velocities occur close to the pillar surfaces (Figure~\ref{fig:single_pillar_regions}). In \textit{Quasi-2D-2}, 48\,\% of the low-velocity region lies inside the near zone, compared with 34\,\% expected if the two regions were placed independently of each other. The two regions therefore overlap partly but are not identical, so the near--far and velocity analyses describe related but not identical preferences.

\paragraph{Evolving velocity regions.} As precipitation progresses, the available pore space decreases, changing the local flow conditions and the extent of low-velocity regions (Figure~S4 in the SM). In \textit{Quasi-2D-2}, the low-velocity region covers 34.0\,\% of the initial pore space at the start. At the last checkpoint, 67.4\,\% of the initial pore space is filled with precipitate, and the low-velocity region covers 4.6\,\% of the initial pore space, which is 14\,\% of the remaining open pore space. With the initial regions, both the cumulative $D$ and the incremental $D$ approach zero (0.02 to 0.09 for the incremental $D$ after the first window; Figure~\ref{fig:timeres}a). With the regions updated at the checkpoints, the incremental $D$ stays between 0.23 and 0.46. The new precipitate is therefore concentrated in regions that are slow at that time, but not in regions that were slow at the start. Because it mostly grows on existing deposits, which slow the flow around them, the positive $D$ may reflect both a preference for slow regions and proximity to existing precipitate. These two effects cannot be separated here. At later stages, only a small part of the remaining pore space is classified as low velocity, making the interpretation of $D$ more sensitive to the evolving spatial distribution of precipitates.

\paragraph{Shear stress.} In \textit{Quasi-2D-2}, the in-plane shear stress had a mean of 1.8\,mPa and a median of 1.05\,mPa (Figure~S7a in the SM). It is highest close to the pillar surfaces and decreases with distance from them. The wall shear stress on the top and bottom plates was on average 6.6 times larger (11.9\,mPa). 
We therefore consider wall shear stress to be the more relevant measure of the shear experienced in the microfluidic chip. Because wall shear stress is directly proportional to velocity magnitude under this assumption, we focus our analysis on the velocity field. Further details are provided in Section~S7 of the SM.

\paragraph{Link to permeability.} The location of the precipitate matters for permeability, because precipitate concentrated in part of the flow path reduces permeability more than the same amount distributed evenly \citep{Hommel2018, Weinhardt2022}. In \textit{Quasi-2D-2}, the permeability decreases strongly while the precipitate is concentrated near the inlet (Figure~\ref{fig:distribution_maps}a) and continues to decrease as the distribution becomes more homogeneous (Figure~\ref{fig:distribution_maps}b) \citep{Weinhardt2022}.
A detailed analysis of permeability is beyond the scope of this note and will be presented in future studies. 

\section{Limitations}
\label{sec:lims}
The interpretation of Jacobs' index has some limitations. First, the index itself is dependent on the method of dividing the pore space into different regions. Depending on the threshold for distance or velocities used, one can end up with different values of $D$, which makes it necessary to indicate the choice and the sensitivity of thresholds. Second, in the early stage of an experiment only a small amount of precipitate is present, so $D$ is based on few precipitate pixels and can be very sensitive to their exact location, particularly when the precipitates form clusters. Third, the near zone is only a few pixels wide (4\,pixel, about 36\,\textmu m), so $D$ is sensitive to small registration errors between frames and to bright pixels at the pillar edges that may be segmented as precipitate. This is most relevant in the first images, when little precipitate is present. Small values of $D$ should therefore be interpreted with caution. Fourth, once the precipitate fraction exceeds the area share of a region, $D$ cannot reach $+1$ anymore, because the precipitate in that region cannot exceed its area. For the near zone (34\,\% of the pore area), the maximum possible $D$ decreases from 1 at 34\,\% precipitate to 0.32 at 67.7\,\%. In \textit{Quasi-2D-2}, $D$ had already dropped to 0.04 at 27\,\% precipitate, before this limit applies, so the decrease is not caused by it. Finally, a single value of $D$ describes the overall preference across the porous domain but does not capture spatial variations along the flow direction, such as the higher precipitation near the inlet observed in \textit{Quasi-2D-2}.

\section{Conclusions}

This Technical Note presents a framework that links flow simulations to images of microfluidic experiments, so that the location of precipitates can be described quantitatively. The pore space is divided into regions by the distance to the solid surfaces, or the local velocity, and Jacobs' selectivity index compares the precipitate in each region with the share of the pore area that the region occupies. The index is bounded between $-1$ and $+1$, which makes the results easy to interpret and to compare between regions and time points.

In the application experiment \textit{Quasi-2D-2}, initial precipitation occurred predominantly close to the pillar surfaces ($D=0.82$) and in low-velocity regions. When the regions were kept fixed based on the initial pore geometry, this preference almost disappeared as precipitation progressed. In contrast, $D$ remained clearly positive for the connected-cluster analysis (up to 27\,\% precipitate fraction) and, for most of the experiment, when the velocity regions were recalculated from flow simulations and applied to the newly formed precipitate.

The incremental analyses shed light on these differences. During the first interval, corresponding to about 5\,\% precipitate fraction, new precipitation was concentrated near the pillar surfaces. Later, it was distributed roughly in proportion to the remaining open pore area, both in the near zone and in the low-velocity regions of the initial flow field. Most of the newly formed precipitate grew from existing precipitate rather than forming at new nucleation sites. In contrast, when the velocity regions were updated, new precipitation continued to concentrate in the low-velocity regions.

These results are consistent with new precipitate extending from existing deposits into regions that are slow at that time, rather than into the regions that were slow at the start of the experiment. Because the deposits themselves slow the flow around them, this does not show that the local velocity controls where the precipitate forms. The observed preference therefore depends on how the regions and the precipitate are defined. The spatial distribution across the whole device is also important: in \textit{Quasi-2D-2}, precipitation first accumulated close to the inlet and then spread more uniformly in the flow direction, while permeability continued to decrease \citep{Weinhardt2022}. This highlights the importance of considering precipitate location together with permeability changes.

The index depends on how the pore space is divided and is uncertain when only a little precipitate is present (Section~\ref{sec:lims}). The framework can be adapted to other microfluidic porous media systems and processes, such as biofilm growth and particle deposition, provided that their spatial distributions can be identified from images. Where a matching velocity field is available, e.g., from simulations or from measurements such as PIV, the framework also links spatial precipitation patterns to local flow conditions and, where permeability is available, to its evolution. The near--far distance analysis can additionally be applied without any flow information, wherever only image data are available.

\section*{STATEMENTS AND DECLARATIONS}
\begin{bmsec}[Use of AI Tools]
AI-assisted tools were used during the preparation of this work. Claude (Anthropic; Sonnet 5.5 and Opus 5.5, accessed between October and December 2026) was used for language editing and for suggestions on the wording of the manuscript text. Claude Code (Anthropic) was used to help write and run the analysis scripts for the incremental analysis, the check of the maximum possible $D$, and the control analyses reported in Section~S8 and Section~\ref{evolving}. All scripts and reported numbers were checked by the authors. The study design, the interpretation of the results, and the conclusions are those of the authors. No AI tool was used to generate or modify image content; the figures were produced by the analysis scripts.
\end{bmsec}
\begin{bmsec}[Supplementary Material]
Supplementary Material (Figures~S1--S8) is provided at the end of this note.
\end{bmsec}

\begin{datres}
The segmented images, simulated velocity and pressure fields, analysis scripts, derived data, and the PGM images used as input for the flow simulations are stored in a DaRUS repository \citep{Bozkurt2026Dataset} and will be made publicly available with a DOI after peer review. \\
The simulation tool MicroSim (v0.1.0) is archived on Zenodo \cite{Weinhardt2026} and is freely accessible through the European Galaxy platform (\href{https://usegalaxy.eu/?tool_id=toolshed.g2.bx.psu.edu/repos/ufz/microsim/microsim/0.1.0\%2Bgalaxy0}{MicroSim on usegalaxy.eu}). The computational resources required to perform the simulations are provided free of charge, without the
need for local software installation.
\end{datres}

\begin{bmsec}[Author Contributions]
\textbf{Kerem Bozkurt}: Conceptualization, Methodology, Software, Formal analysis, Investigation, Visualization, Writing - original draft. 
\textbf{Holger Class}: Conceptualization, Writing - Review \& Editing, Supervision, Funding acquisition.
\textbf{Felix Weinhardt}: Conceptualization, Methodology (flow simulations), Writing - Review \& Editing, Supervision. 
\end{bmsec}

\begin{bmsec}[Conflicts of Interest]
The authors declare no conflicts of interest.
\end{bmsec}

\begin{ack}
The authors acknowledge the DFG under Germany's Excellence Strategy (EXC 2075, project 390740016), SFB 1313 (project 327154368).
Felix Weinhardt thanks the Alexander von Humboldt Foundation for supporting this work through a Feodor-Lynen Research Fellowship.
\end{ack}

\begin{orcaulist}
\orcaulistitem[0000-0003-4916-4164]{Kerem Bozkurt}
\orcaulistitem[0000-0002-4476-8017]{Holger Class}
\orcaulistitem[0000-0002-1758-9427]{Felix Weinhardt}
\end{orcaulist}

\renewcommand{\doi}[1]{doi:\ \href{https://doi.org/#1}{{\urlstyle{rm}\nolinkurl{#1}}}}
\bibliographystyle{plainnat}
\bibliography{Bibliography}

\clearpage
\renewcommand{\thefigure}{S\arabic{figure}}
\setcounter{figure}{0}
\section*{Supplementary Material}

\section*{S1 Simulated velocity and pressure fields}

\begin{figure}[htbp]
\centering
\fbox{%
\begin{minipage}{0.95\columnwidth}
\centering
\figorbox{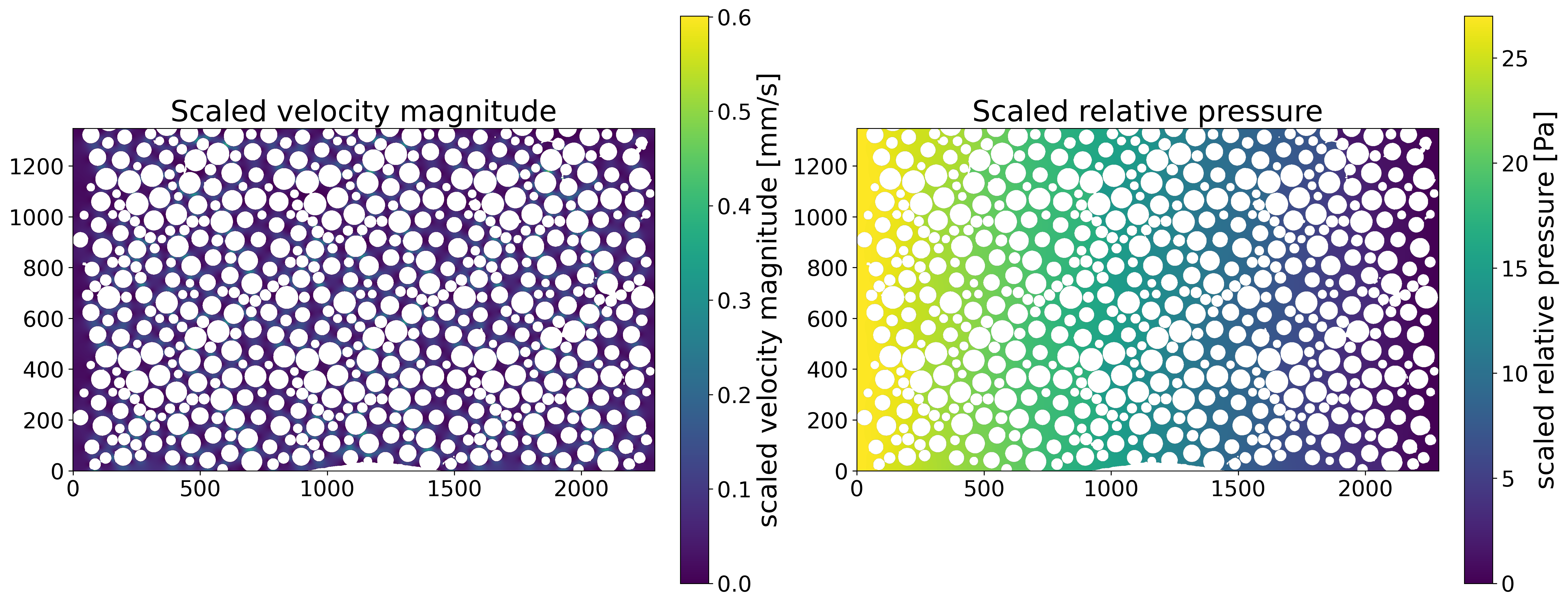}{0.95\columnwidth}
\captionof{figure}{Scaled reference flow field used for classification by velocity of \textit{Quasi-2D-2}. The left panel shows the scaled velocity magnitude $|v|$ in mm/s, while the right panel shows the scaled relative pressure field in Pa. The velocity field was scaled to match the experimental Darcy velocity, and the pressure field was expressed relative to the minimum pressure value.}
\label{fig:scaled_velocity_pressure}
\end{minipage}%
}
\end{figure}

Figure~\ref{fig:scaled_velocity_pressure} shows the scaled velocity magnitude and the relative pressure field of the initial pore geometry of \textit{Quasi-2D-2}, from which the low- and high-velocity regions and the shear stress were derived.

\section*{S2 Near-zone width}

\begin{figure}[ht!]
\centering
\fbox{%
\begin{minipage}{0.95\columnwidth}
\centering
\figorbox{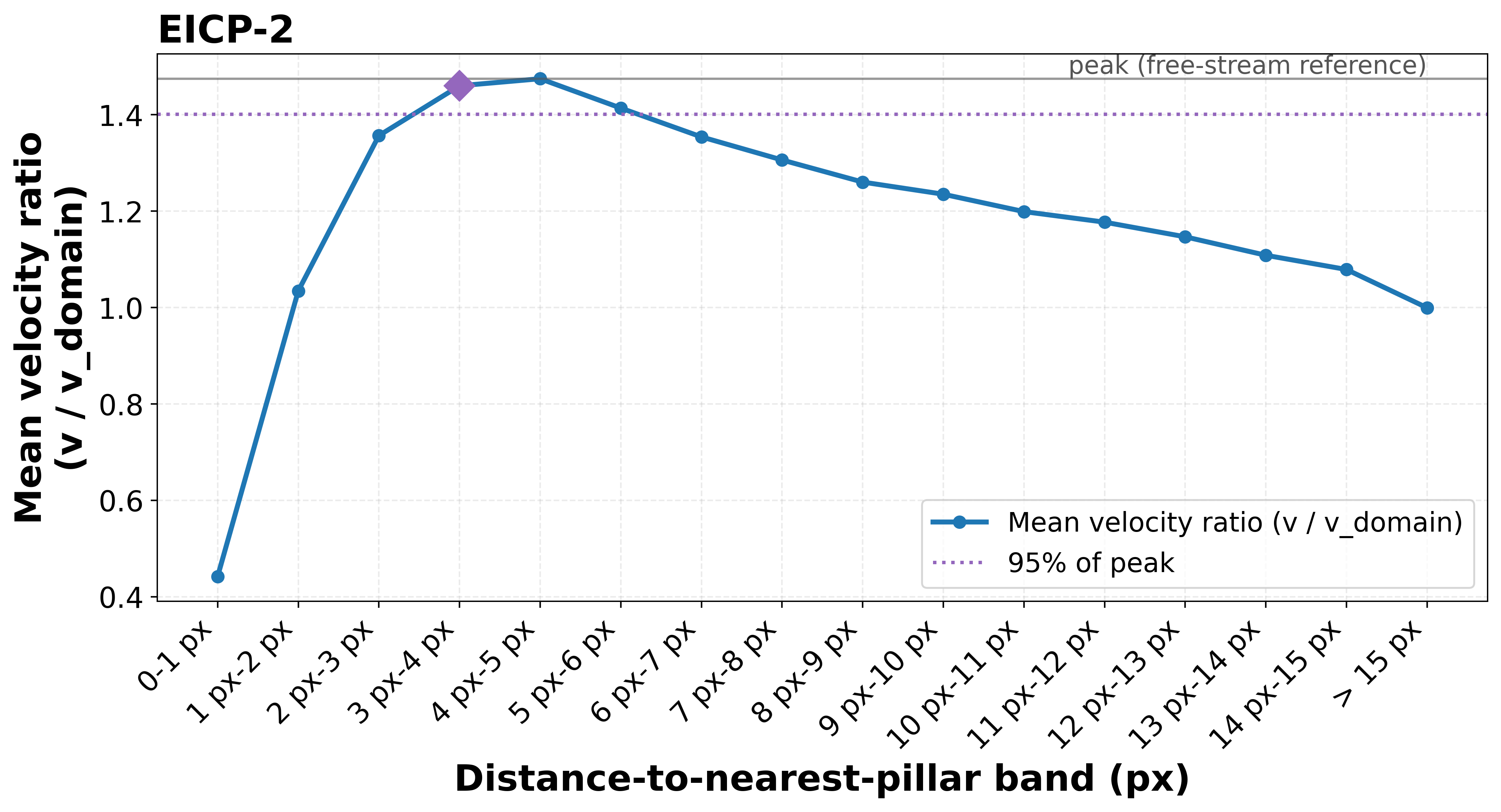}{0.95\columnwidth}
\captionof{figure}{Determination of the near-zone width for \textit{Quasi-2D-2}. Mean velocity as a function of distance from the nearest pillar surface. The dotted line indicates 95\,\% of the local maximum velocity used as the recovered-flow reference. The first distance band at which this value is reached lies within 3--4\,pixel.}
\label{fig:boundary_layer}
\end{minipage}%
}
\end{figure}

\paragraph{Mean velocity as a function of the distance from the pillars.} For each distance range, the velocity was averaged over all pore pixels located at that distance from their nearest pillar, so each value combines contributions from many different pillar surfaces throughout the domain rather than from a single pillar. The resulting profile is shown in Figure~\ref{fig:boundary_layer}.

\section*{S3 Sensitivity of the preference index to the thresholds}

\begin{figure}[ht!]
\centering
\fbox{%
\begin{minipage}{0.95\columnwidth}
\centering
\figorbox{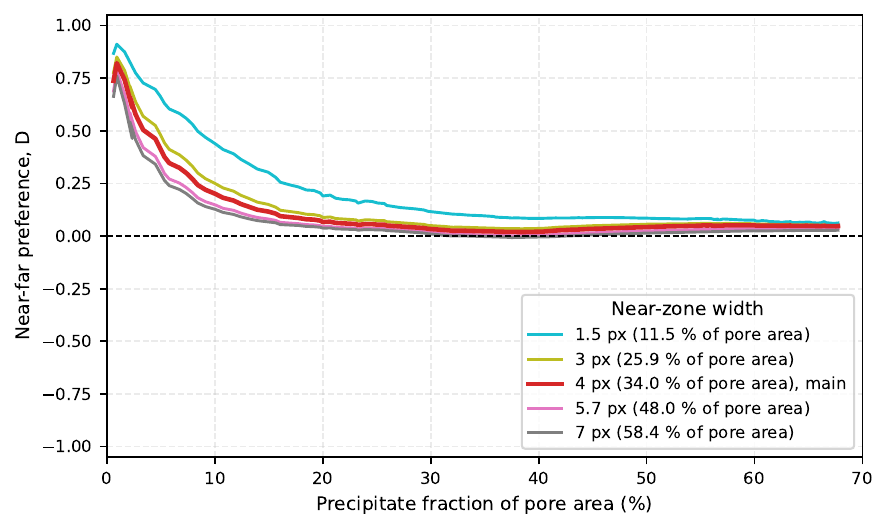}{0.95\columnwidth}\\[2pt]
\figorbox{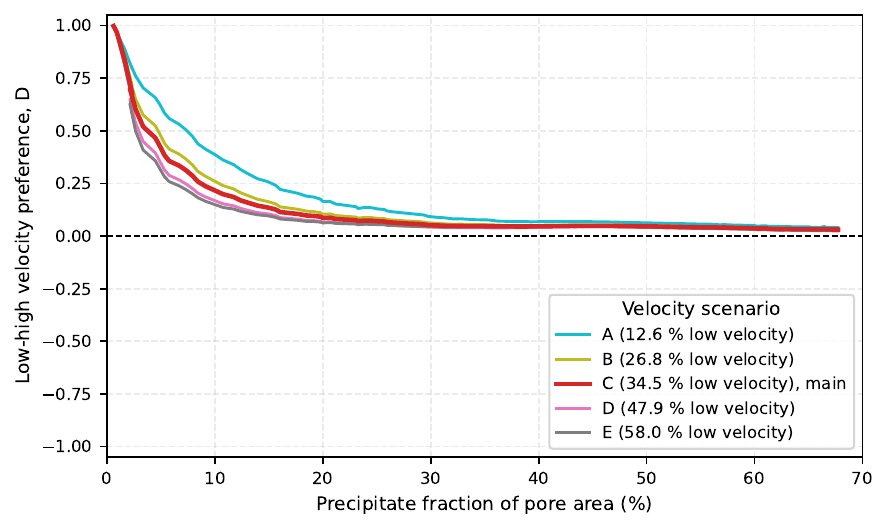}{0.95\columnwidth}
\captionof{figure}{Sensitivity of Jacobs' selectivity index to the selected thresholds for \textit{Quasi-2D-2}. a) Effect of the near-zone width (1.5 to 7\,pixel) on the near--far preference index. The 4\,pixel width used in the main analysis is highlighted. b) Effect of the low-velocity threshold (scenarios A--E, low-velocity area from 12.6 to 58.0\,\% of the pore area) on the low--high velocity index. Scenario C (34.0\,\%) was used in the main analysis.}
\label{fig:sensitivity}
\end{minipage}%
}
\end{figure}

The near-zone width and the size of the low-velocity region were varied to test how strongly Jacobs' selectivity index depends on the selected thresholds (Figure~\ref{fig:sensitivity}).

\section*{S4 Evolving velocity regions}

\begin{figure}[ht!]
\centering
\fbox{%
\begin{minipage}{0.95\columnwidth}
\centering
\figorbox{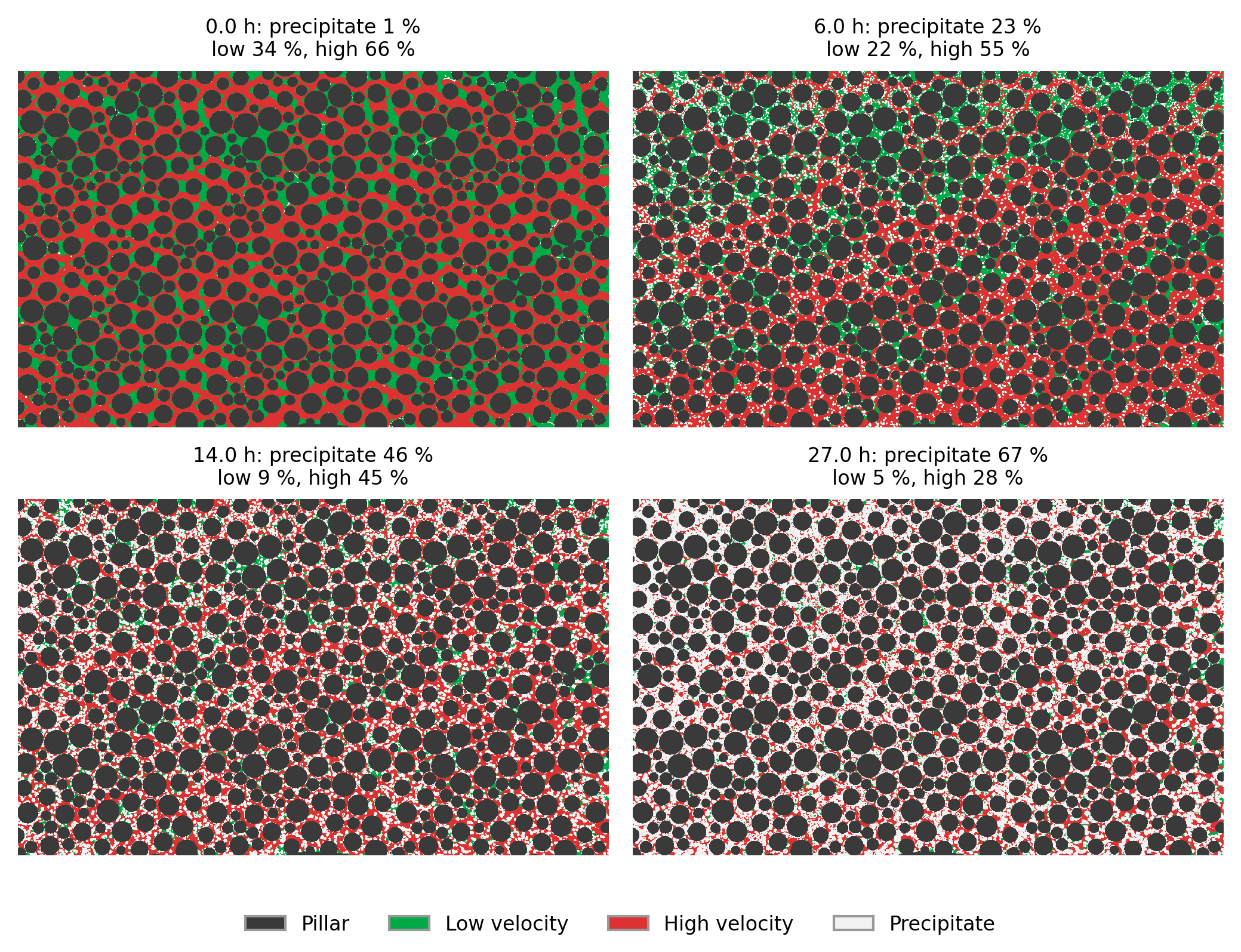}{0.95\columnwidth}
\captionof{figure}{Low- and high-velocity regions of \textit{Quasi-2D-2} at four checkpoints (scenario C). At each checkpoint the regions were re-computed from the flow field of the remaining pore space. Green: low-velocity region, red: high-velocity region, white: precipitate, dark grey: pillars. The percentages in the panel titles are fractions of the initial pore space.}
\label{fig:SI_regions}
\end{minipage}%
}
\end{figure}

Figure~\ref{fig:SI_regions} shows how the low- and high-velocity regions change at four checkpoints during precipitation, as described in Section~2.5.3 of the main text.

\section*{S5 Distribution of the precipitate across the porous domain}

\begin{figure}[ht!]
\centering
\fbox{%
\begin{minipage}{0.97\textwidth}
\centering
\figorbox{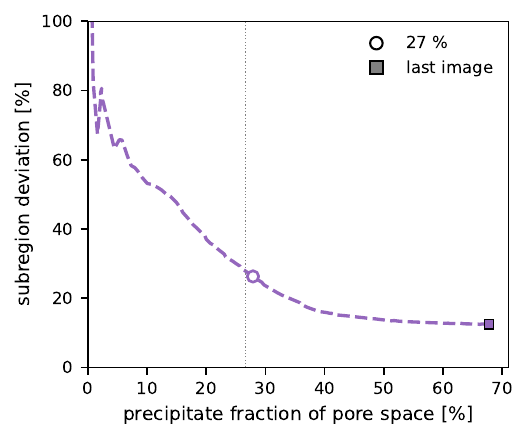}{0.47\textwidth}\hfill
\figorbox{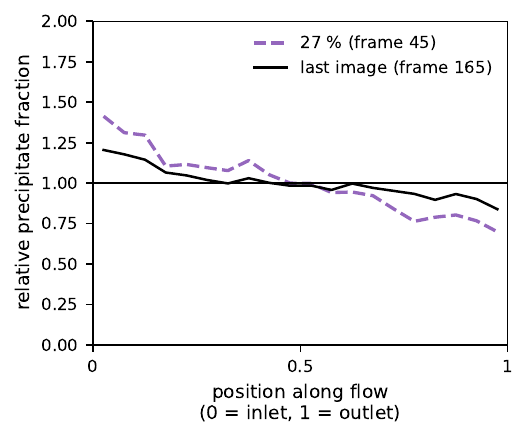}{0.47\textwidth}
\captionof{figure}{Summary of the precipitate distribution of \textit{Quasi-2D-2}. a) Subregion deviation as a function of the precipitate fraction of the pore space. b) Relative precipitate fraction along the flow direction from the inlet (0) to the outlet (1) at 27\,\% precipitate and in the last image.}
\label{fig:distribution_plots}
\end{minipage}%
}
\end{figure}

Figure~\ref{fig:distribution_plots} shows the subregion deviation and the profile of the relative precipitate fraction along the flow direction, which supplement the maps shown in the main text (Figure~4).

\section*{S6 Uncertainty of the selectivity index}

\begin{figure}[ht!]
\centering
\fbox{%
\begin{minipage}{0.97\textwidth}
\centering
\figorbox{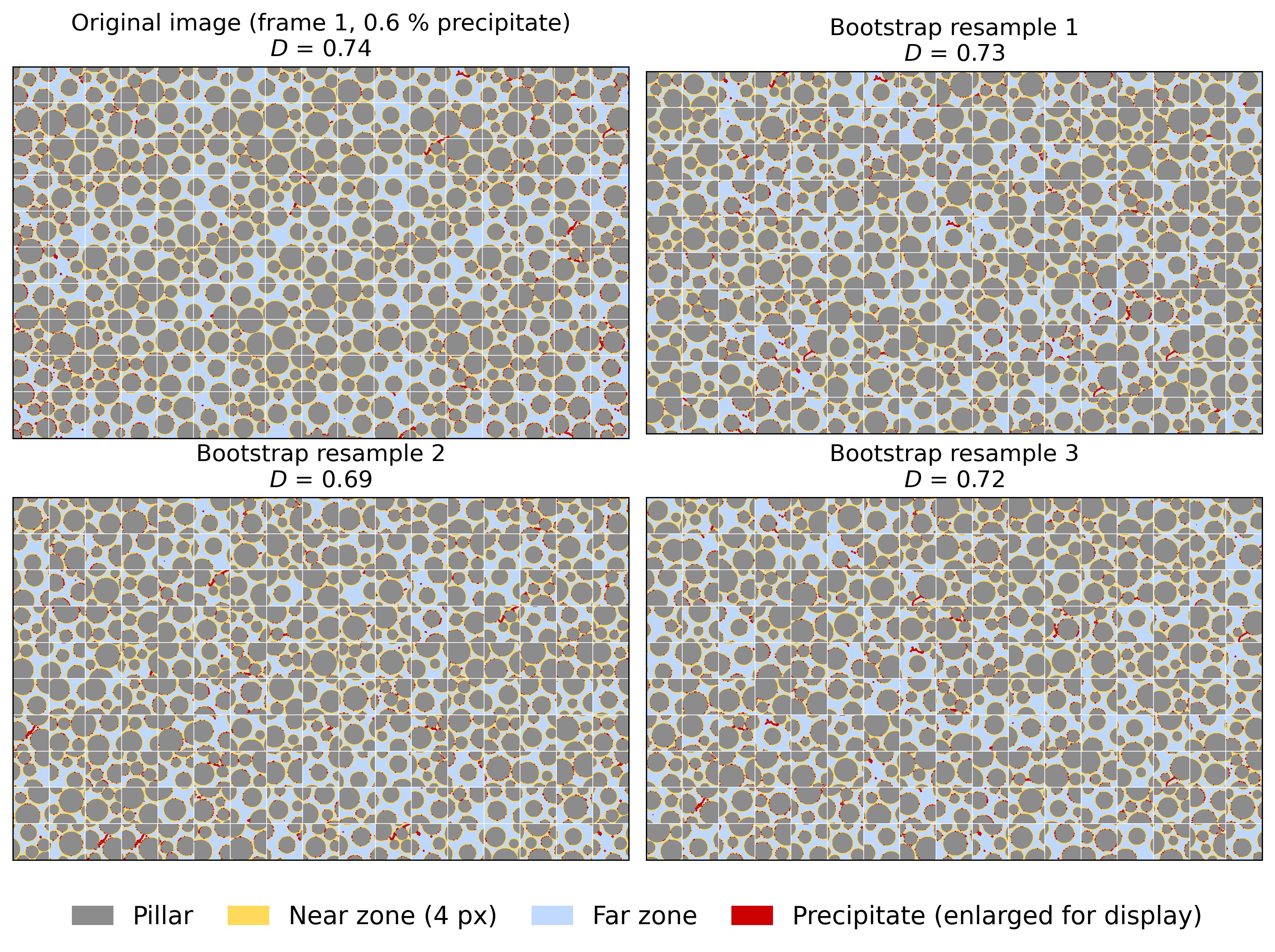}{0.80\textwidth}
\captionof{figure}{Example of the spatial block bootstrap for \textit{Quasi-2D-2} (first image, 0.6\,\% precipitate, $w=4$\,pixel). Top left: original image with the near zone (yellow), far zone (blue), pillars (gray) and precipitate (red, enlarged for display), divided into subregions of about $128\times128$\,pixel (white lines). The other panels show three bootstrap resamples. $D$ of the original image is 0.74 and $D$ of the three resamples is 0.73, 0.69 and 0.72. The mosaics are for display only: each subregion is shown by its upper left $128\times128$\,pixel part, whereas $D$ of a resample is calculated from the summed pixel counts of the complete subregions.}
\label{fig:bootstrap_examples}
\end{minipage}%
}
\end{figure}

The uncertainty of $D$ was estimated with a spatial block bootstrap. The analysis window is divided into 170 subregions of about $128\times128$\,pixel, 170 of them are drawn at random with replacement, and $D$ is recalculated from the summed pixel counts of the drawn subregions. Repeating this 2000 times gives the 95\,\% interval. Figure~\ref{fig:bootstrap_examples} shows the original first image and three such resamples.

In the first image (0.6\,\% precipitate), the near--far preference index was $D=0.74$ with a 95\,\% bootstrap interval of 0.67--0.81, and the low/high-velocity preference index was $D=0.997$ with an interval of 0.995--0.999. The early preference therefore does not depend on a few subregions. At 27\,\% precipitate, the near--far and low/high-velocity indices were $D=0.04$ (95\,\% bootstrap interval 0.03--0.06) and $D=0.06$ (0.04--0.08); in the last image, they were $D=0.05$ (0.04--0.05) and $D=0.03$ (0.02--0.04).

\section*{S7 Shear stress}
\begin{figure}[ht!]
\centering
\fbox{%
\begin{minipage}{0.97\textwidth}
\centering
\figorbox{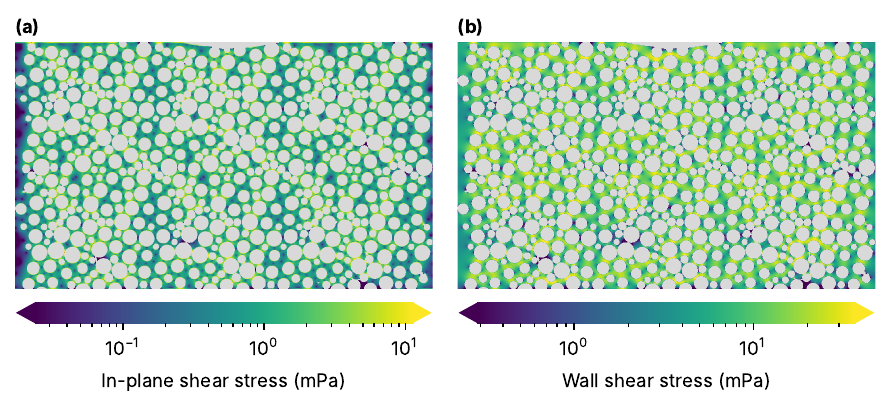}{0.95\textwidth}
\captionof{figure}{Shear stress of the initial flow field of \textit{Quasi-2D-2} (logarithmic color scale, mPa). a) In-plane shear stress $\tau=2\mu|e|$. b) Wall shear stress $6\mu|\mathbf v|/H$ on the top and bottom plates. Pillars are shown in gray.}
\label{fig:shear}
\end{minipage}%
}
\end{figure}

\paragraph{In-plane shear stress.} The in-plane shear stress was calculated from the same scaled reference velocity field that was used in the velocity analysis (Section~2.5.2 of the main text). Using the two-dimensional formulation of the rate-of-strain tensor described by \citet{BergVanWunnik2017}, its components were determined from the spatial gradients of the velocity field as follows:
\[
e_{xx} = \frac{\partial v_x}{\partial x}, \qquad
e_{yy} = \frac{\partial v_y}{\partial y}, \qquad
e_{xy} = \frac{1}{2}\left(\frac{\partial v_x}{\partial y} + \frac{\partial v_y}{\partial x}\right),
\]
and the magnitude of the rate of strain as $|e| = \sqrt{e_{xx}^2 + e_{yy}^2 + 2e_{xy}^2}$. The viscous shear stress of the Newtonian fluid is then
\[
\tau = 2\,\mu\,|e|,
\]
with the dynamic viscosity $\mu = 10^{-3}$~Pa\,s (water at 20~$^{\circ}$C). The derivatives were calculated with central differences on the pixel grid of the scaled velocity field. Solid pixels were set to zero velocity (no-slip condition) before differentiating, and $\tau$ was evaluated in the fluid pixels only (Figure~\ref{fig:shear}a). This stress describes the lateral shear between the pillars, not the wall shear stress.

\paragraph{Wall shear stress.} In a channel of height $H=35$\,\si{\micro\metre}, the shear stress on the top and bottom walls, estimated for a parabolic profile as $6\mu|\mathbf v|/H$, is on average 6.6 times larger than the in-plane shear stress (11.9\,mPa for \textit{Quasi-2D-2}). Because it is proportional to the depth-averaged velocity, its map (Figure~\ref{fig:shear}b) has the same pattern as the velocity map.

\paragraph{Scaling.} The absolute values of both shear stresses scale linearly with the flow rate. They correspond to the Darcy velocity of 0.024\,mm/s of the last flow step (0.6\,$\mu$L/min); for the first flow step (2.4\,$\mu$L/min) they would be four times higher.

\paragraph{Use of the initial flow field.} The analysis was based only on the initial flow field. As the precipitate accumulates, the pore geometry and the shear stress fields change.

\section*{S8 Incremental near--far analysis}
In the main text, the cumulative index $D$ is calculated from all precipitate accumulated up to each time point, relative to the initial pore area. Here, the incremental index was calculated for the newly formed precipitate in successive intervals of 5 percentage points of the precipitate fraction, which shows where new precipitation occurs. The new precipitate of an interval is the precipitate mask at the end of the interval minus the mask at its start, and it is compared with the pore area that is still open at the start of the interval. The analysis window and the near zone ($w=4$\,pixel) are the same as in the main analysis. We also split the new precipitate into two parts. If it touches precipitate that was already present at the start of the interval, we call it growth, because an existing deposit gets larger. If it forms separately from any existing precipitate, we call it nucleation, because it is a new deposit. 

\begin{figure}[ht!]
\centering
\fbox{%
\begin{minipage}{0.95\columnwidth}
\centering
\figorbox{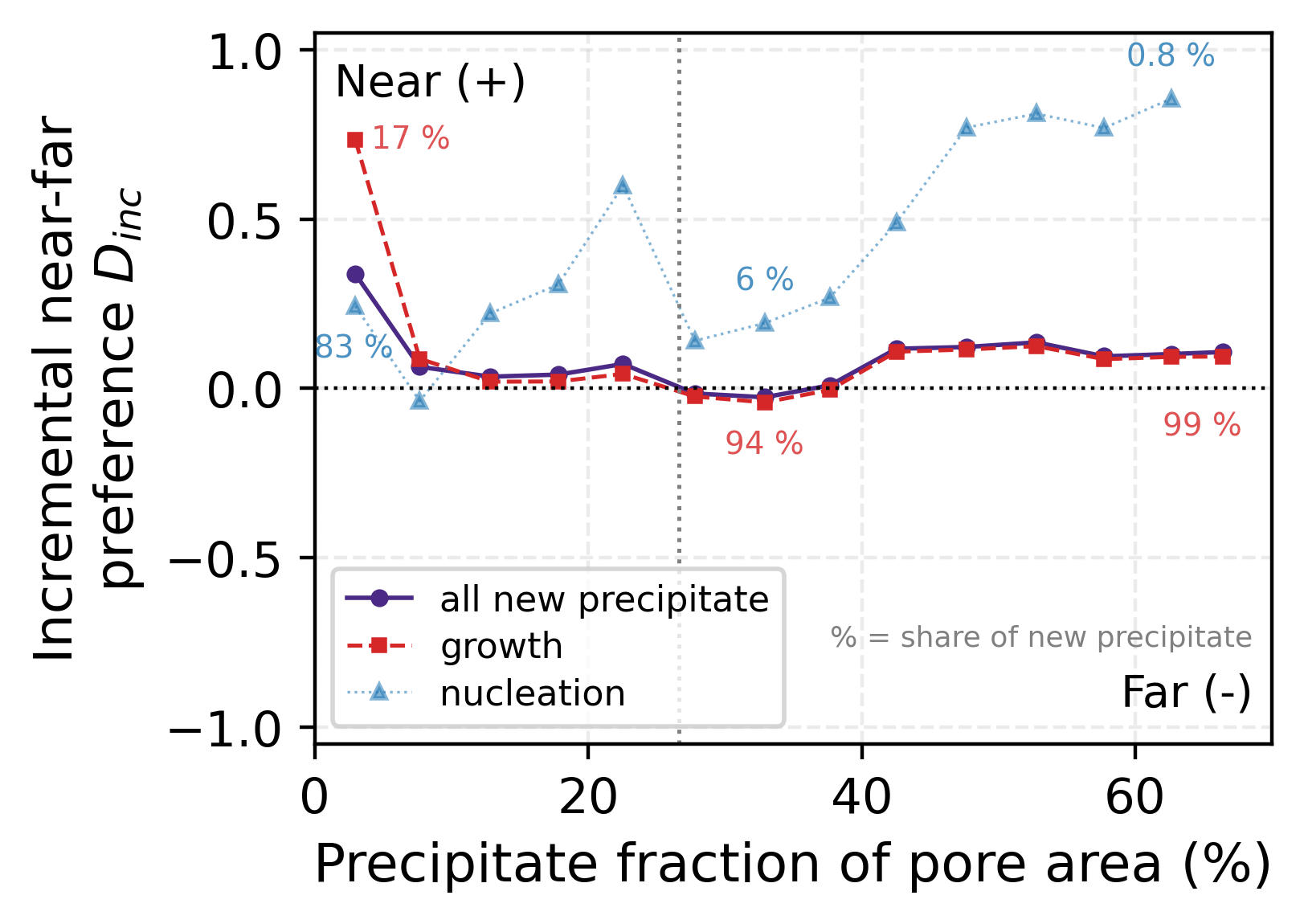}{0.75\columnwidth}
\captionof{figure}{Incremental near--far $D$ for successive intervals of 5 percentage points of the precipitate fraction in \textit{Quasi-2D-2} ($w=4$\,pixel). Solid: all new precipitate; dashed: growth; dotted: nucleation. The percentages give the share of the new precipitate of that interval (red: growth, blue: nucleation). The vertical dotted line marks a precipitate fraction of 27\,\%.}
\label{fig:incremental}
\end{minipage}%
}
\end{figure}

In the first interval, almost no precipitate exists yet, so most of the new precipitate counts as nucleation (83\,\%). In all later intervals, growth dominates (81 to 99\,\% of the new precipitate). This is why the purple line (all new precipitate) and the red line (growth) in Figure~\ref{fig:incremental} lie almost on top of each other after the first interval. The blue line (nucleation) reaches high values at some points, but these rest on only a small part of the new precipitate and therefore hardly change the total.

\end{document}